\documentclass[11pt,bull-l]{amsart}
\usepackage[top = 0.9in, bottom = 0.9in, left =1in, right = 1in]{geometry}
\usepackage[utf8]{inputenc}
\usepackage[usenames,dvipsnames,cmyk]{xcolor}
\usepackage[colorlinks=true, linkcolor=MidnightBlue, citecolor=MidnightBlue, urlcolor=MidnightBlue]{hyperref}
\usepackage{listings}
\usepackage{multimedia} 
\usepackage{graphicx}
\usepackage{comment}
\usepackage[english]{babel}
\usepackage{amsfonts,amscd,amssymb,amsmath,mathrsfs}
\usepackage{wrapfig}
\usepackage{multirow}
\usepackage{verbatim,cite}
\usepackage{float}
\usepackage{cancel}
\usepackage{caption}
\usepackage{subcaption}
\usepackage{mathdots}
\usepackage{bbm}
\usepackage{tikz}
\usetikzlibrary{decorations.markings, arrows.meta, positioning, calc}
\usepackage{xcolor}
\usepackage[algoruled]{algorithm2e}
\usepackage{paper-defs}

\title{Long-time computations of KdV and mKdV soliton gases}
\author{Cade Ballew}
\address{Department of Mathematics, Tulane University, New Orleans, LA, USA}
\email{cballew@tulane.edu}

\author{Deniz Bilman}
\address{Department of Mathematical Sciences, University of Cincinnati, Cincinnati, OH, USA}
\email{bilman@uc.edu}

\author{Thomas Trogdon}
\address{Department of Applied Mathematics, University of Washington, Seattle, WA, USA}
\email{trogdon@uw.edu}

\begin{document}
	\begin{abstract}
		{
		We develop a numerical method for computing the long-time evolution of soliton gas solutions of the Korteweg--de Vries and focusing modified Korteweg--de Vries equations, including gases superimposed with additional solitons. Such solutions are characterized by Riemann--Hilbert problems on a number of disjoint intervals for which the appropriate steepest descent deformations depend on a parameter $\xi=\frac{x}{4t}$. 
        The key ingredients to the method are the numerical construction of a $g$-function whose jump contour varies with $\xi$ and a two-stage solution procedure that first eliminates jump conditions amenable to specialized bases and frames, then treats the remainder. For the Korteweg--de Vries equation, a residue condition at the origin must additionally be imposed. The method does not require extended-precision arithmetic or time-stepping, and we demonstrate accuracy through $t=10^6$.
		}
	\end{abstract}
	\maketitle

	\section{Introduction}
	A soliton gas is a large ensemble of solitons of an integrable nonlinear wave equation, interacting weakly in the rarefied regime and strongly in the dense regime. The concept goes back to the work of Zakharov~\cite{Zak71}, who derived a kinetic equation for a rarefied gas, and the kinetic description was later extended to dense gases~\cite{ElK05}. We refer the reader to the comprehensive review article~\cite{sol-gas-survey} and the references therein.

	The observation behind the construction of such solutions from an integrable systems point of view is the so-called dressing method~\cite{ZakharovM85}. This idea was employed in~\cite{primitive-potentials} to construct the primitive potentials, which can be taken as initial data for a solution modeling a soliton gas. The long-time asymptotics of such a solution were established rigorously in~\cite{Girotti2021} for a single pair of bands, where the behavior was found to depend on the ray $\xi=\frac{x}{4t}$. As this quantity decreases, the solution passes from a region in which it decays exponentially, through a region in which it is a modulated elliptic wave, to a region in which it is an unmodulated one. The analogous analysis for focusing mKdV~\cite{Girotti2023} further resolves the motion of a trial soliton through a dense gas.

	The state of the art for computing such solutions is largely limited to superposing $N$ solitons for $N$ large, which requires extended-precision arithmetic because the underlying linear system is exponentially ill-conditioned~\cite{GelashA18}, or to implementing an asymptotic formula, which is available only for a single pair of bands and ceases to be accurate outside of asymptotic regimes~\cite{Girotti2021, Girotti2023}. In~\cite{EffSG}, the current authors avoided high-precision arithmetic by using Deift--Zhou steepest descent deformations~\cite{DeiftZ93} to, in effect, precondition the singular integral equations associated with the Riemann--Hilbert problem, discretized in bases that encode the endpoint behavior of its solution~\cite{Bilman2022, RHISM}. The resulting method computes a gas supported on many pairs of bands, nonlinearly superimposed with solitons, but only outside unbounded wedges emanating from the origin, i.e., the rays along which the gas is modulated. Resolving the modulated regions is substantially more involved, requiring a $g$-function whose jump contour varies with the ray, local deformations at the moving band endpoints, and capturing more exotic endpoint behavior for which we use Jacobi polynomial frames in place of a single weighted basis.
	
	In this article, we introduce a method to compute a class of soliton gases in the context of the Korteweg--de Vries (KdV) equation 
	\begin{equation}
		u_t + 6 u u_x + u_{xxx} = 0,\quad -\infty<x<\infty,
		\label{eq:KdV}
	\end{equation}
	and (focusing) modified Korteweg--de Vries (mKdV) equation 
	\begin{equation}
		u_t + 6 u^2 u_x + u_{xxx} = 0,\quad -\infty<x<\infty,
		\label{eq:mKdV}
	\end{equation}
	based on the numerical solution of their Riemann--Hilbert problem (RHP) representations. The method can be considered as an extension of~\cite{EffSG} to the entire $(x,t)$-plane, except narrow transition regions about the critical rays displayed in Figure~\ref{fig:mod-regions} and determined in Appendix~\ref{sect:alpha}. We present the method in the context of the mKdV equation; the KdV equation introduces additional complications that we address in Section~\ref{sect:kdv}. 
	
	Fix $G\in\mathbb{N}$ and consider a collection of disjoint intervals $\im(a_k, b_k)$, $k=1,\ldots,G$, on the imaginary axis such that $0< a_k < b_k<a_{k+1}$ for each $1\leq k \leq G-1$. Denote the union of these intervals and their reflections by
	\begin{equation*}
		\im\Sigma_+ := \bigcup_{k=1}^G \im(a_k, b_k)\qquad \text{and} \qquad \im\Sigma_- := \bigcup_{k=1}^G \im(-b_k, -a_k),
	\end{equation*}
	with the convention that all intervals are oriented upwards. The reflection coefficients governing soliton accumulation are assumed to be of the form
	\begin{equation}\label{eq:r1-practice}
		r_1(\im z) = \frac{1}{2}f_k(z)w_k(z), \quad w_k(z) := (z-a_k)^{\mathfrak{a}_k}(b_k-z)^{\mathfrak{b}_k},\quad z\in I_k:=(a_k,b_k), \quad k=1,\ldots,G,
	\end{equation}
	for constants $\mathfrak{a}_k,\mathfrak{b}_k\in\left\{-\tfrac{1}{2},\tfrac{1}{2}\right\}$ and functions $f_k$ that are analytic in a neighborhood of $[a_k,b_k]$ and satisfy\footnote{For the mKdV equation, the functions $f_k$ may instead be negative on some or all intervals $[a_k,b_k]$. Taking all $f_k$ negative gives an anti-soliton gas, while allowing both signs gives a hybrid soliton and anti-soliton gas.} $f_k(z)>0$ for $z\in[a_k,b_k]$. For $\lambda\in\im\Sigma_-$, $r_1$ is defined by symmetry: $r_1(\lambda)=r_1(-\lambda)$.
	\begin{remark}\label{rem:general-exponents}
		Treating general exponents $\mathfrak a_k,\mathfrak b_k\in(-1,1)$ requires local solutions and deformations at the band endpoints, in the same way that we treat the neighborhoods of $\pm\alpha_j$ in Section~\ref{sect:deform}. These are easily constructed because of the triangular jump conditions.
	\end{remark}
	\noindent With these definitions, we consider the following RHPs which we take as the definitions of KdV and mKdV soliton gases, respectively:
	\begin{rhp}[Pure KdV soliton gas]
		Let $(x,t)\in\mathbb{R}\times\mathbb{R}_{+}$ be fixed. Find a $1\times 2$ row-vector-valued function $\mathbf{M}(\lambda)= \mathbf{M}(\lambda;x,t)$ with the following properties:
		\begin{itemize}
			\item[]\textbf{Analyticity:} $\mathbf{M}(\lambda)$ is analytic for $\lambda\in\mathbb{C}\setminus\mathrm{cl}( \im\Sigma_+ \cup \im \Sigma_-)$, admitting continuous boundary values on\footnote{$\mathrm{cl}(\Sigma)$ denotes the closure of a set $\Sigma$.} $\im\Sigma_+ \cup \im \Sigma_-$.
			\item[]\textbf{Jump conditions:} The boundary values $\mathbf{M}^+(\lambda)$ (resp.\@ $\mathbf{M}^-(\lambda)$) from the left (resp.\@ right) are related via
			\begin{align*}
				\mathbf{M}^+(\lambda)&=\mathbf{M}^-(\lambda)\begin{pmatrix} 1 & 0 \\ -2\im r_1(\lambda)\ex^{2\im(x \lambda + 4 t \lambda^3)} & 1\end{pmatrix},\quad \lambda\in \im(a_k,b_k),\\
				\mathbf{M}^+(\lambda)&=\mathbf{M}^-(\lambda)\begin{pmatrix} 1 &  2\im r_1(\lambda)\ex^{-2\im(x\lambda + 4 t \lambda^3)} \\ 0 & 1\end{pmatrix},\quad \lambda\in \im(-b_k,-a_k), \quad k=1,\ldots,G.
			\end{align*}
			\item[]\textbf{Normalization:} $\mathbf{M}(\lambda)=\begin{pmatrix} 1 & 1\end{pmatrix} + \mathrm{O}(\lambda^{-1})$ as $\lambda\to\infty$.
			\item[]\textbf{Symmetry condition:} $\mathbf{M}(-\lambda)=\mathbf{M}(\lambda)\sigma_1,\quad  \sigma_1=\begin{pmatrix} 0 & 1 \\ 1 & 0 \end{pmatrix}$.
		\end{itemize}
		\label{rhp:KdV}
	\end{rhp}
	\begin{rhp}[Pure mKdV soliton gas]
		Let $(x,t)\in\mathbb{R}\times\mathbb{R}_{+}$ be fixed. Find a $2\times 2$ matrix-valued function $\mathbf{M}(\lambda)= \mathbf{M}(\lambda;x,t)$ with the following properties:
		\begin{itemize}
			\item[]\textbf{Analyticity:} $\mathbf{M}(\lambda)$ is analytic for $\lambda\in\mathbb{C}\setminus\mathrm{cl}( \im\Sigma_+ \cup \im \Sigma_-)$, admitting continuous boundary values on $\im\Sigma_+ \cup \im \Sigma_-$.
			\item[]\textbf{Jump conditions:} The boundary values $\mathbf{M}^+(\lambda)$ (resp.\@ $\mathbf{M}^-(\lambda)$) from the left (resp.\@ right) are related via
			\begin{align*}
				\mathbf{M}^+(\lambda)&=\mathbf{M}^-(\lambda)\begin{pmatrix} 1 & 0 \\ 2\im r_1(\lambda)\ex^{2\im(x \lambda + 4 t \lambda^3)} & 1\end{pmatrix},\quad \lambda\in \im(a_k,b_k),\\
				\mathbf{M}^+(\lambda)&=\mathbf{M}^-(\lambda)\begin{pmatrix} 1 &  2\im r_1(\lambda)\ex^{-2\im(x\lambda + 4 t \lambda^3)} \\ 0 & 1\end{pmatrix},\quad \lambda\in \im(-b_k,-a_k), \quad k=1,\ldots,G.
			\end{align*}
			\item[]\textbf{Normalization:} $\mathbf{M}(\lambda)=\bI + \mathrm{O}(\lambda^{-1})$ as $\lambda\to\infty$.
		\end{itemize}
		\label{rhp:mKdV}
	\end{rhp}
    Endpoint conditions are also required. Specifically, we require, for cases of KdV and mKdV, respectively\footnote{This is the general singularity structure for $\mathfrak a_k,\mathfrak b_k \neq 0$.  If, for example, $\mathfrak a_k = 0$, then we would allow a logarithmic singularity at $\lambda = \im a_k$.}, 
    \begin{align}
        \mathbf M(\lambda) = \begin{pmatrix} \mathrm{O}(1 + |w_k(-\im\lambda)|) & \mathrm{O}(1)\end{pmatrix}, \quad \mathbf M(\lambda) = \begin{pmatrix} \mathrm{O}(1 + |w_k(-\im\lambda)|) & \mathrm{O}(1)\\
        \mathrm{O}(1 + |w_k(-\im\lambda)|) & \mathrm{O}(1) \end{pmatrix}, \quad \lambda \to \im a_k, \im b_k,
        \label{basic-endpoint}
    \end{align}
with corresponding conditions in the lower half-plane
implied by the respective symmetries, where for the mKdV
case we have
$\mathbf{M}(\overline{\lambda})
=\sigma_2\overline{\mathbf{M}(\lambda)}\sigma_2$,
with $\sigma_2$ denoting the second Pauli matrix.
Both \rhref{rhp:KdV} and \rhref{rhp:mKdV} have unique solutions~\cite{Girotti2021,Girotti2023}. Given a solution $\bM$ to \rhref{rhp:KdV}, the soliton gas solution of~\eqref{eq:KdV} is recovered from the second-order term at infinity~\cite{prod-recov}:
	\begin{equation*}
		u(x,t) = -\lim_{\lambda\to\infty} 2 \lambda^2 (\bM_1(\lambda;x,t)\bM_2(\lambda;x,t) - 1).
	\end{equation*}
	Likewise, given a solution $\bM$ to \rhref{rhp:mKdV}, the soliton gas solution of~\eqref{eq:mKdV} is recovered from the residue at infinity:
	\begin{equation*}
		u(x,t) = \lim_{\lambda\to\infty} 2\im \lambda \bM_{12}(\lambda;x,t).
	\end{equation*}
	As in~\cite{EffSG}, we rotate the $\lambda$-plane clockwise by defining $z=-\im\lambda$ and $r(z)=2r_1(\im z)$. The numerical method we describe below approximates $\bY(z)=\bM(\im z)$.
	
	Figure~\ref{fig:mkdv-g3-intro} shows a soliton gas solution of~\eqref{eq:mKdV} at $t=40$ with associated Riemann--Hilbert jump conditions supported on three pairs of bands, nonlinearly superimposed with two solitons, computed with the method presented here. All seven regions of the $(x,t)$-plane in Figure~\ref{fig:mod-regions} (with $G=3$) appear, from the leftmost unmodulated region to the rightmost one, where the solitons have passed through the gas
    and only the two solitons remain. Figure~\ref{fig:mkdv-g3-long} shows the whole solution at time $t=1$, where the regions are only 10 to 20 units of $x$ wide. See Figure~\ref{fig:soliton-gas-wide-1} for a soliton gas solution of~\eqref{eq:KdV} with associated Riemann--Hilbert jump conditions  supported on five (pairs of) bands and nonlinearly superimposed with five solitons. This is a longer-time evolution of~\cite[Figure 1]{EffSG}.
	\begin{figure}
		\centering
		\resizebox{.93\linewidth}{!}{%
			\begin{tikzpicture}[xscale=1.70, yscale=1.00, >=Stealth, font=\small]
				\colorlet{modcolor}{red!10}
				\colorlet{unmodcolor}{blue!10}
				\def\R{3.3} 
				\def\rlab{3.48} 
				\def\rtxt{3.00} 
				\def\rwin{2.10}
				\def\hw{0.26}
				\foreach \lo/\hi/\c in {0/28/unmodcolor, 28/60/modcolor,
				                         60/98/unmodcolor, 98/118/modcolor,
				                         118/143/unmodcolor, 143/162.5/modcolor,
				                         162.5/180/unmodcolor} {
					\fill[\c] (0,0) -- (\lo:\R) arc (\lo:\hi:\R) -- cycle;
				}
				\foreach \a/\anch/\lab in {%
					28/{west}/{$\xi_{3,2}\approx 8.41$},
					60/{south west}/{$\xi_{3,1}\approx 3.48$},
					118/{south east}/{$\xi_{2,1}\approx-4.04$},
					143/{south east}/{$\xi_{1,2}\approx-6.58$},
					162.5/{east}/{$\xi_{1,1}\approx-8.84$}} {
					\draw[thick, darkgray] (0,0) -- (\a:\R);
					\node[font=\scriptsize, anchor=\anch, inner sep=1.5pt] at (\a:\rlab) {\lab};
				}
				\draw[thick, darkgray] (0,0) -- (98:\R);
				\node[font=\scriptsize, anchor=south, xshift=-5pt, inner sep=1.5pt]
					at (98:\rlab) {$\xi_{2,2}\approx-0.28$};

				\draw[->, thick] (-4.1,0) -- (4.1,0) node[right] {$x$};
				\draw[->, thick] (0,-0.2) -- (0,3.9) node[above] {$t$};
				\foreach \a/\labelangle/\L/\g/\kind/\xmin/\xmax in {
					14/14/(g)/0/unmod./1478/1498,
					44/44/(f)/1/mod./941/961,
					76/76/(e)/1/unmod./246/266,
					108/108/(d)/2/mod./-355/-335,
					130.5/130.5/(c)/2/unmod./-860/-840,
					154/154/(b)/3/mod./-1244/-1224,
					170/172.5/(a)/3/unmod./-1665/-1645} {
					\node[font=\fontsize{7}{8.5}\selectfont, align=center, inner sep=1pt] at (\labelangle:\rtxt)
						{\L\,genus\,$\g$\\\kind};
					\draw[thick, BrickRed]
						($(\a:\rwin)+(-\hw,0)$) -- ($(\a:\rwin)+(\hw,0)$);
					\draw[thick, BrickRed]
						($(\a:\rwin)+(-\hw,-0.09)$) -- ($(\a:\rwin)+(-\hw,0.09)$);
					\draw[thick, BrickRed]
						($(\a:\rwin)+(\hw,-0.09)$) -- ($(\a:\rwin)+(\hw,0.09)$);
					\node[font=\tiny, text=BrickRed!80!black, anchor=south, inner sep=0.5pt]
						at ($(\a:\rwin)+(-\hw,0.10)$) {$\xmin$};
					\node[font=\tiny, text=BrickRed!80!black, anchor=north, inner sep=0.5pt]
						at ($(\a:\rwin)+(\hw,-0.10)$) {$\xmax$};
				}
			\end{tikzpicture}
		}\\[0.5ex]
		\includegraphics[width=.93\linewidth]{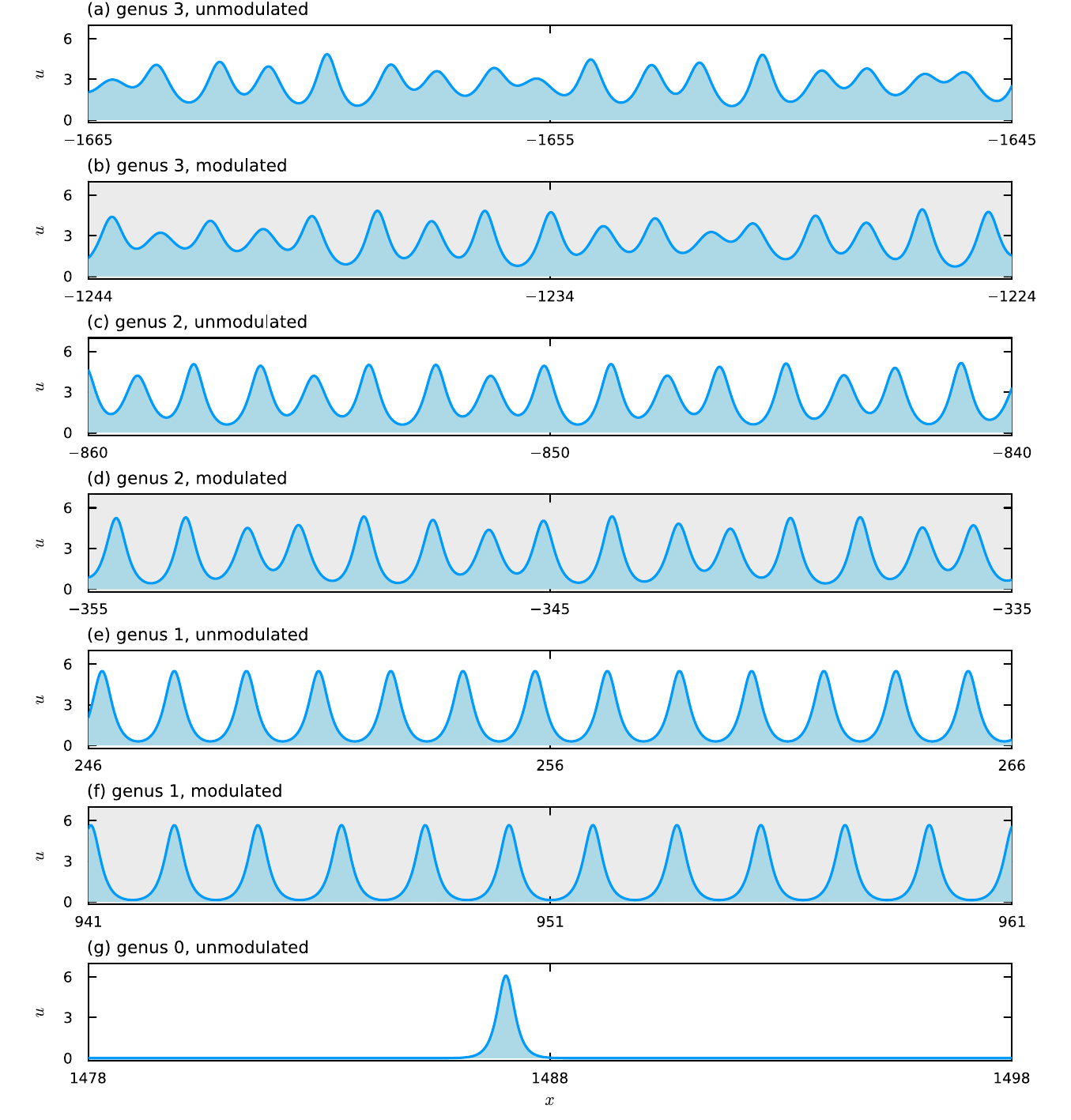}
		\caption{mKdV soliton gas at $t=40$ with $r_1(\lambda)$ supported on three pairs of bands, nonlinearly superimposed with two solitons. Top: Deformation regions (cf. Figure~\ref{fig:mod-regions}), critical values, and selected plot windows. Bottom: $u(x,40)$ on the selected intervals of length $20$.}
		\label{fig:mkdv-g3-intro}
	\end{figure}
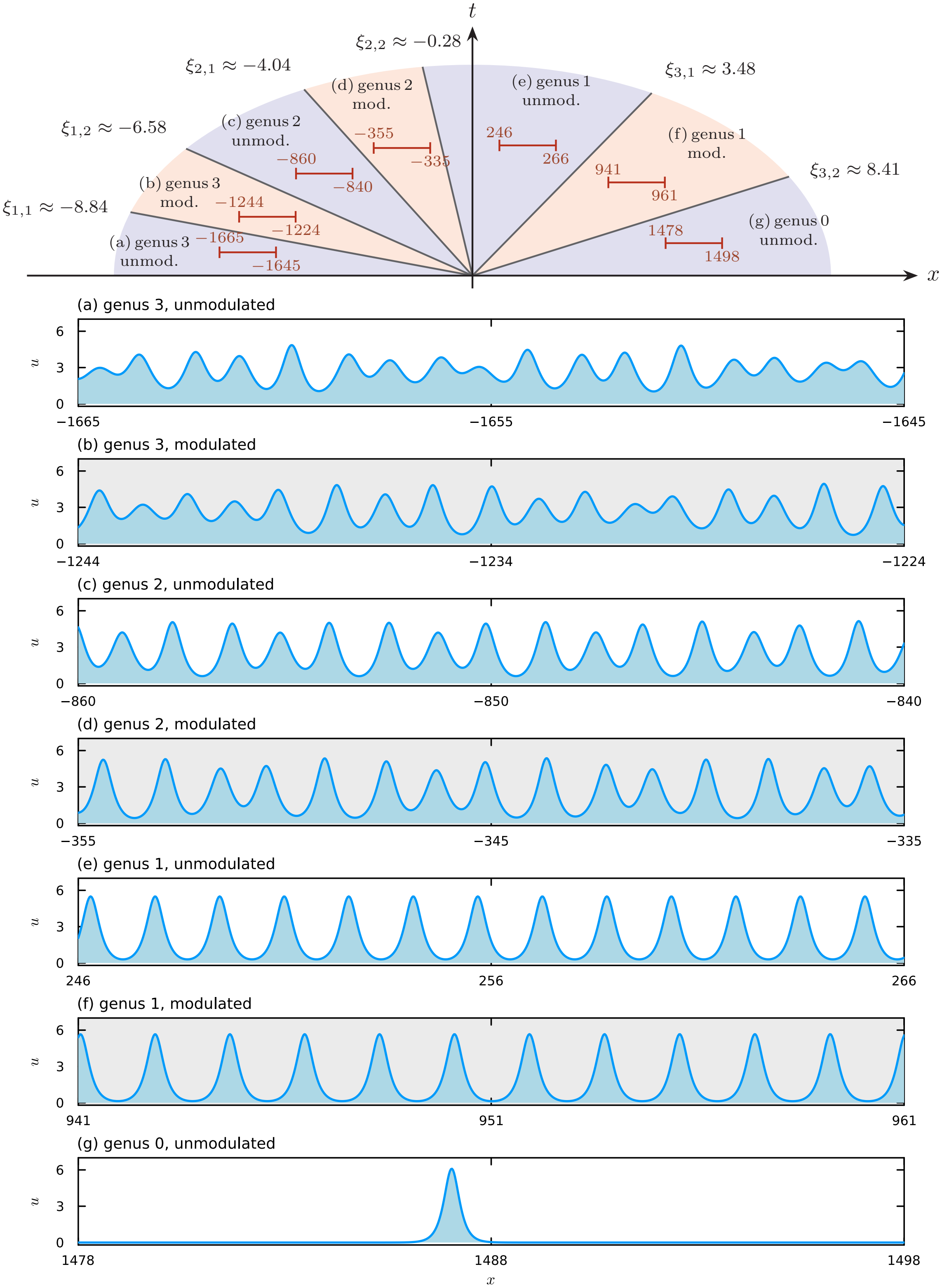
	\begin{figure}
		\centering
		\includegraphics[width=\linewidth]{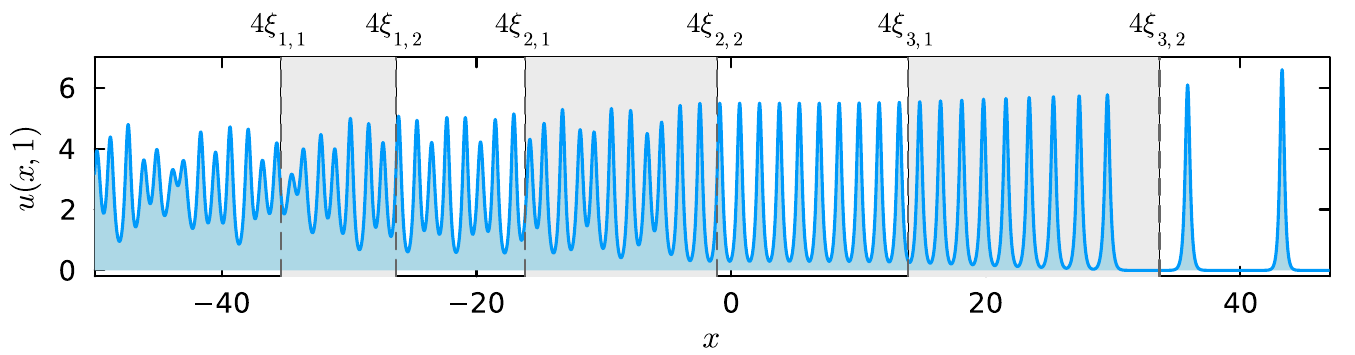}
		\caption{The soliton gas of Figure~\ref{fig:mkdv-g3-intro} at $t=1$, with dashed lines at $x=4\xi_{j,k}$ and the modulated regions shaded.}
		\label{fig:mkdv-g3-long}
	\end{figure}
	\begin{figure}[t]
		\centering
		\includegraphics[width=\linewidth]{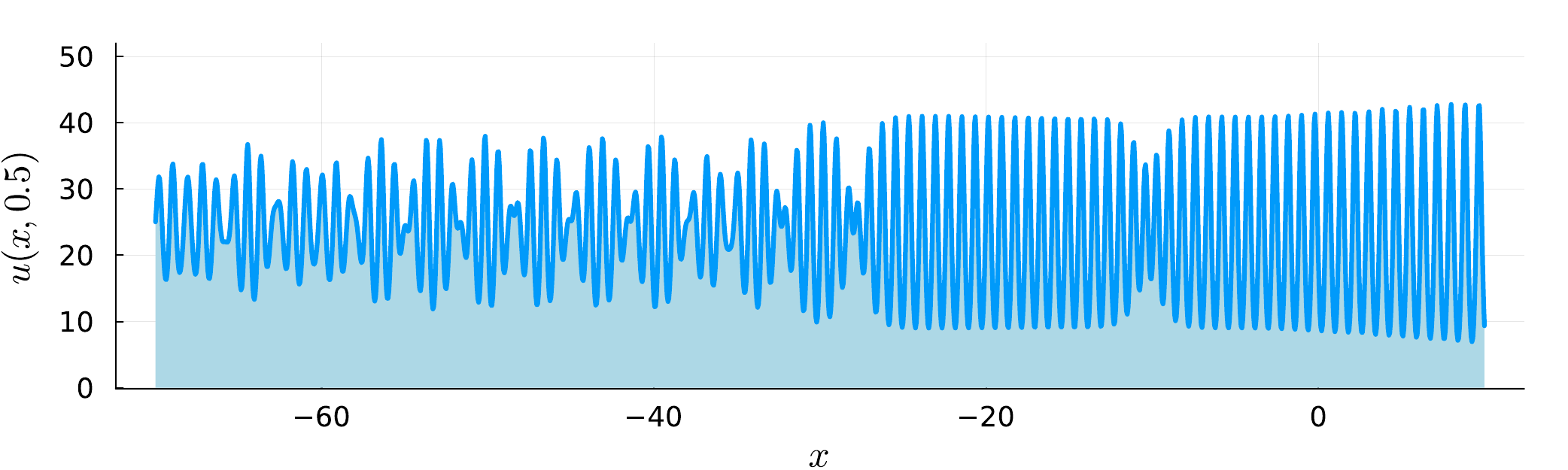}\\
		\includegraphics[width=\linewidth]{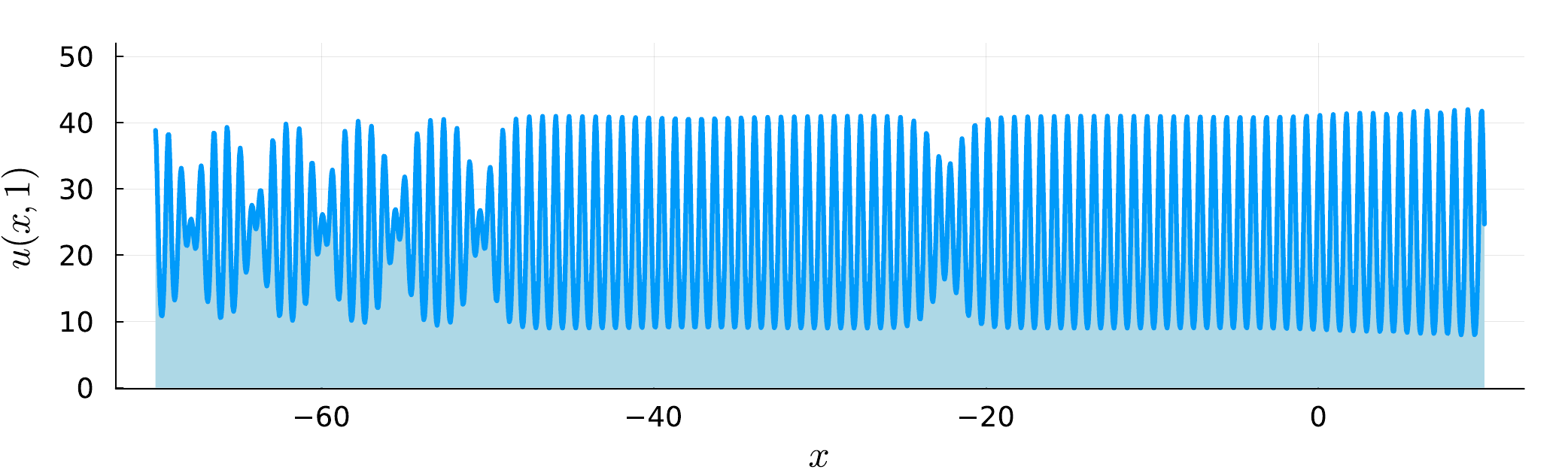}\\
		\includegraphics[width=\linewidth]{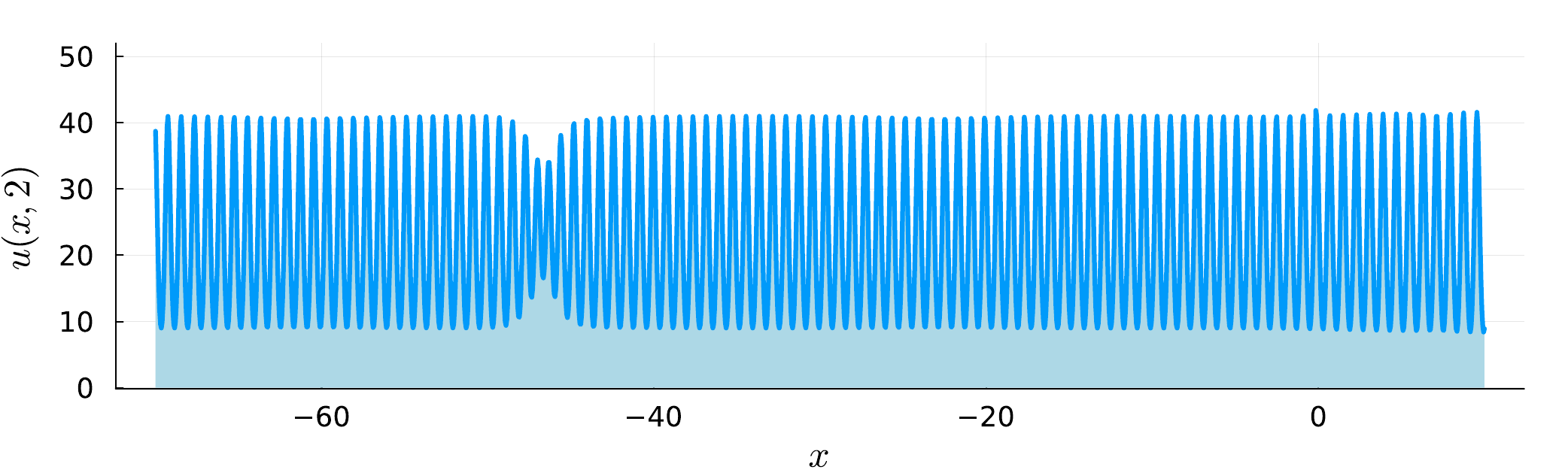}
		\caption{KdV soliton gas with $r_1(\lambda)$ supported on five pairs of bands, nonlinearly superimposed with five solitons.
			Cf.~\cite[Figure 1]{EffSG}.}
		\label{fig:soliton-gas-wide-1}
	\end{figure}
	Figure~\ref{fig:wedge} provides the density plot of a soliton gas with associated Riemann--Hilbert jump conditions supported on a single pair of bands, nonlinearly superimposed with two solitons. The numerical method we develop is uniformly accurate in the wedge-shaped region where that of~\cite{EffSG} breaks down, away from narrow transition regions at its boundary.
	\begin{figure}
		\includegraphics[width=\linewidth]{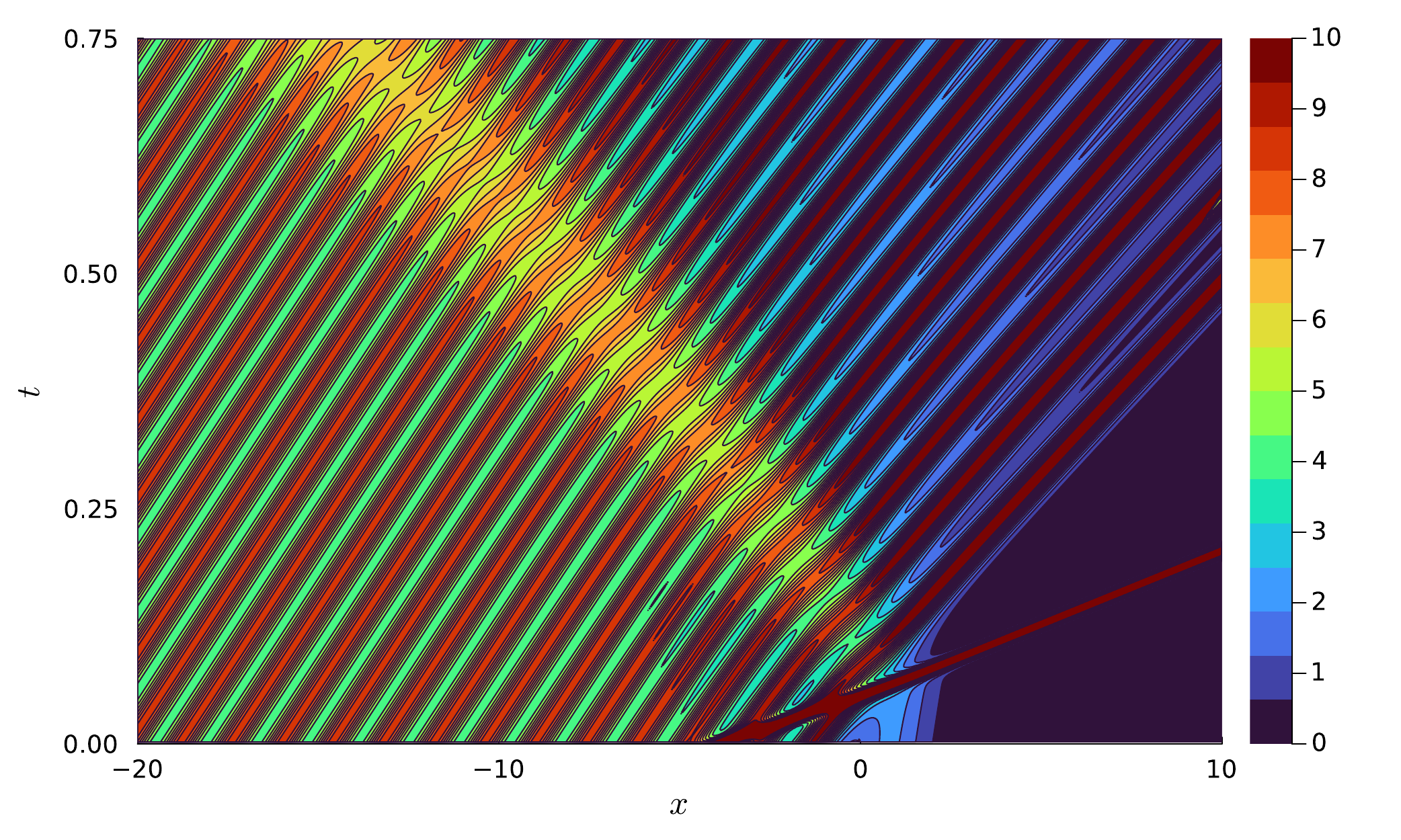}
		\caption{Density plot of a KdV soliton gas with $r_1(\lambda)$ supported on a single pair of bands with two additional solitons. 
			Cf.~\cite[Figure 3]{EffSG}.}
		\label{fig:wedge}
	\end{figure}

The method uses Deift--Zhou steepest descent deformations to, in effect, precondition the singular integral formulations of \rhref{rhp:KdV} and \rhref{rhp:mKdV}. The deformations we employ vary in the $(x,t)$-plane and depend on the parameter $\xi:=\frac{x}{4t}$. In particular, we partition the $(x,t)$-plane into wedges as in Figure~\ref{fig:mod-regions}, where the critical values $\xi_{1,1},\xi_{1,2},\xi_{2,1},\ldots,\xi_{G,2}$ are computed as described in Appendix~\ref{sect:alpha}, and apply different deformations in each region. We do not establish here that the critical values have the ordering $\xi_{1,1}<\xi_{1,2}<\xi_{2,1}<\ldots<\xi_{G,2}$ shown in Figure~\ref{fig:mod-regions}, although we expect this to be the case. Because the critical values depend only on the band endpoints and are computed before any specific $(x,t)$ is considered, this ordering is directly verified at the start of each computation that we report. A departure from this ordering would alter the partition of the $(x,t)$-plane but neither the deformations nor the numerical method that we develop. 

In the unmodulated regions, the jump contour of the so-called $g$-function is independent of $\xi$, while in the modulated regions, one must first compute the modulation parameter $\alpha_j(\xi)$ as described in Appendix~\ref{sect:alpha} to determine this contour. The previously developed numerical method~\cite{EffSG} is uniformly accurate in the genus $0$ and genus $G$ unmodulated regions and can be easily extended to the remaining unmodulated regions. 

In the present work, we develop a numerical Riemann--Hilbert method that computes KdV and mKdV soliton gas solutions with uniform accuracy throughout the $(x,t)$-plane except in narrow transition regions. For moderate values of $T>0$, we extend the numerical deformations from the adjacent asymptotic (modulated or unmodulated) regions into these transition regions and thereby compute the solutions for all $x\in\mathbb{R}$ and $0\leq t\leq T$. These extensions lose uniform accuracy as $T\to\infty$, leaving portions of the transition regions outside the domain of uniformly accurate computation. Uniform long-time accuracy in these transition regions requires further work, involving deformations related to local Riemann--Hilbert problems modeling the collision of $\alpha_j$ with a band endpoint. We leave this for future work.
Solution animations and \texttt{Julia} code used to generate the plots in this paper can be found at \cite{KdVSolitonGas.jl}.
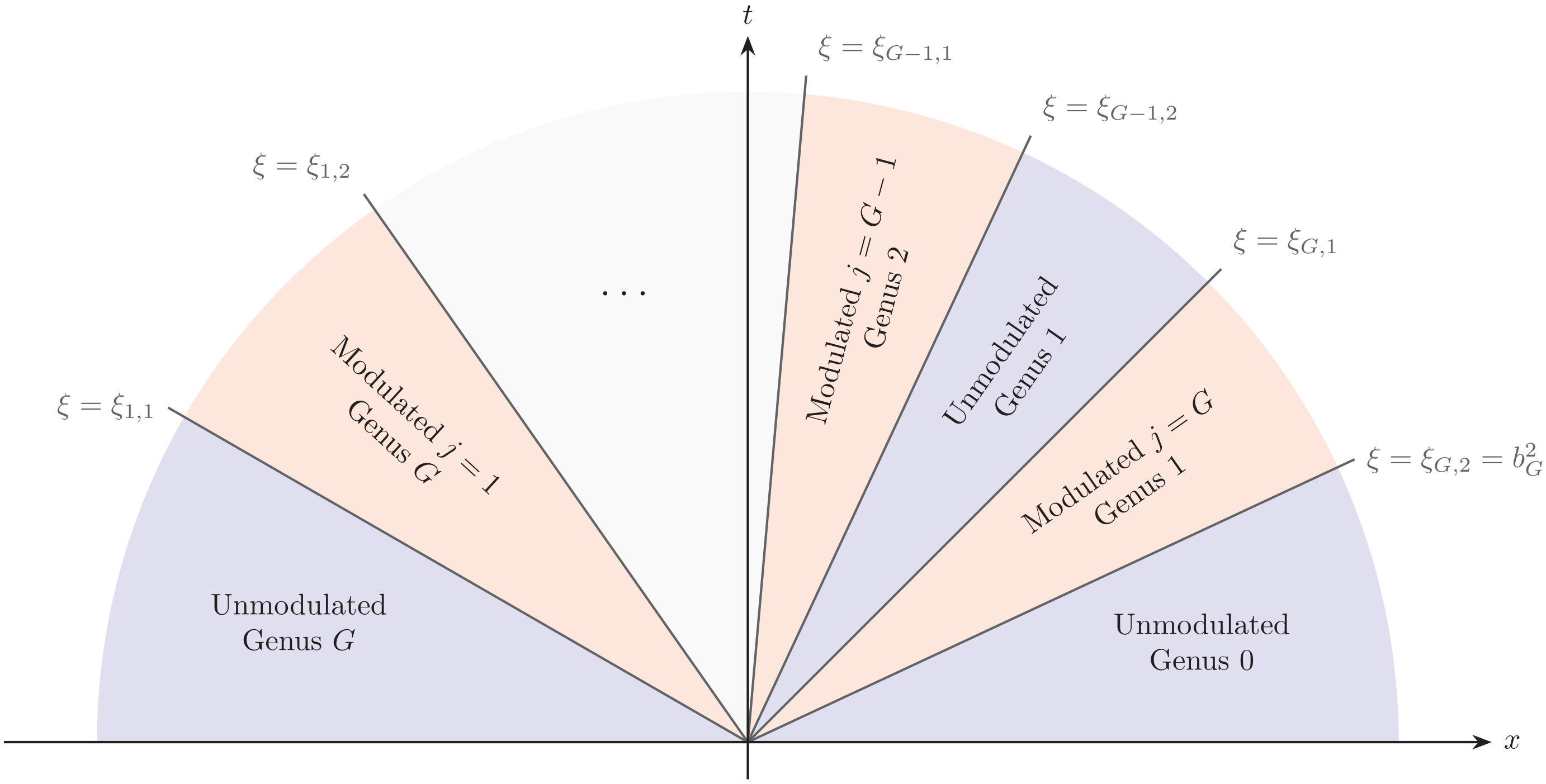
\begin{figure}
	\centering
	\begin{tikzpicture}[scale=2.2, >=Stealth, font=\small]
		\colorlet{modcolor}{red!10}
		\colorlet{unmodcolor}{blue!10}
		
		\fill[unmodcolor] (0,0) -- (0:3.5) arc (0:25:3.5) -- cycle;
		
		\fill[modcolor] (0,0) -- (25:3.5) arc (25:45:3.5) -- cycle;
		
		\fill[unmodcolor] (0,0) -- (45:3.5) arc (45:65:3.5) -- cycle;
		
		\fill[modcolor] (0,0) -- (65:3.5) arc (65:85:3.5) -- cycle;
		
		\fill[gray!5] (0,0) -- (85:3.5) arc (85:125:3.5) -- cycle;
		
		\fill[modcolor] (0,0) -- (125:3.5) arc (125:150:3.5) -- cycle;
		
		\fill[unmodcolor] (0,0) -- (150:3.5) arc (150:180:3.5) -- cycle;
		
		\draw[thick, darkgray] (0,0) -- (25:3.6) node[right] {$\xi = \xi_{G,2}=b_G^2$};
		\draw[thick, darkgray] (0,0) -- (45:3.6) node[above right] {$\xi = \xi_{G,1}$};
		
		\draw[thick, darkgray] (0,0) -- (65:3.6) node[above right] {$\xi = \xi_{G-1,2}$};
		\draw[thick, darkgray] (0,0) -- (85:3.6) node[above right] {$\xi = \xi_{G-1,1}$};
		
		\draw[thick, darkgray] (0,0) -- (125:3.6) node[above left] {$\xi = \xi_{1,2}$};
		\draw[thick, darkgray] (0,0) -- (150:3.6) node[left] {$\xi = \xi_{1,1}$};
		
		\draw[->, thick] (-4,0) -- (4,0) node[right] {$x$};
		\draw[->, thick] (0,-0.2) -- (0,3.8) node[above] {$t$};
		
		\node at (12.5:2.5) [align=center] {Unmodulated \\ Genus 0};
		\node at (35:2.5) [align=center, rotate=35] {Modulated $j=G$ \\ Genus 1};
		\node at (55:2.5) [align=center, rotate=55] {Unmodulated \\ Genus 1};
		\node at (75:2.5) [align=center, rotate=75] {Modulated $j=G-1$ \\ Genus 2};
		
		\node at (105:2.5) {\Large $\dots$};
		
		\node at (137.5:2.5) [align=center, rotate=-42.5] {Modulated $j=1$ \\ Genus $G$};
		\node at (165:2.5) [align=center] {Unmodulated \\ Genus $G$};
		
	\end{tikzpicture}
	\caption{Deformation regions of the $(x,t)$-plane for a genus $G$ soliton gas. The wedge-shaped regions are bounded by rays of the variable $\xi=\frac{x}{4t}$ where the critical values $\xi_{1,1},\xi_{1,2},\xi_{2,1},\ldots,\xi_{G,2}$ are computed as described in Appendix~\ref{sect:alpha}. With an appropriate $g$-function, soliton gas solutions in the unmodulated regions can be evaluated via the method of~\cite{EffSG}, while the current work develops a numerical method valid in the modulated regions.}
	\label{fig:mod-regions}
\end{figure}
	
\section{The $g$-function and an auxiliary function}
To prepare for the coming steepest descent deformations in Section~\ref{sect:deform}, we construct an appropriate $g$-function $\mathfrak g(z)=\mathfrak g(z;\xi)$ and an auxiliary function $\mathfrak h(z)=\mathfrak h(z;\xi,t)$. Once the modulation parameter has been determined, this construction is essentially the same as in~\cite[Section 2.2]{EffSG}, but we simplify the numerical method here by first constructing appropriate functions in the folded plane $\zeta=z^2$.

Given $\xi=\frac{x}{4t}$, $\mathfrak g$ and the modulation parameter are defined based on the deformation region that $\xi$ falls in (Figure~\ref{fig:mod-regions}). If $\xi\in(\xi_{j,1},\xi_{j,2})$ for some $j\in\{1,\ldots,G\}$, we say that $\xi$ is in the $j$th modulated region and seek a modulation parameter $\alpha_j\in(a_j,b_j)$ satisfying $F_j(\xi,\alpha_j)=0$, where $F_j$ is constructed as in Appendix~\ref{sect:alpha}. Whenever such a root is selected, we denote it by $\alpha_j=\alpha_j(\xi)$. If $\xi\in[\xi_{j-1,2},\xi_{j,1}]$ (with the convention that $\xi_{0,2}=-\infty$) for some $j\in\{1,\ldots,G\}$, we say that $\xi$ is in the $j$th unmodulated region and set $\alpha_j=a_j$. Finally, if $\xi\geq\xi_{G,2}=b_G^2$, we say that $\xi$ is in the $(G+1)$th unmodulated region.
\begin{remark}
	For $\xi>b_G^2$, all jump conditions in \rhref{rhp:KdV} and \rhref{rhp:mKdV} are exponentially decaying to the identity matrix, and there is no need for a $g$-function or steepest descent deformations. By convention, we set $\mathfrak{g}$ and $\mathfrak{h}$ to be identically zero in the $(G+1)$th unmodulated region. This case is presented in~\cite[Section 2.1]{EffSG}. The boundary rays $\xi=\xi_{j,1}$ and $\xi=\xi_{j,2}$ are assigned to unmodulated regions, so $\alpha_j$ never takes the degenerate value $b_j$. This is consistent with the one-sided limits taken from within the modulated regions. As $\xi\downarrow\xi_{j,1}$, $\alpha_j(\xi)\to a_j$, corresponding to the $j$th unmodulated case, and as $\xi\uparrow\xi_{j,2}$, $\alpha_j(\xi)\to b_j$, corresponding to the $(j+1)$th unmodulated case.
\end{remark}
\begin{remark}\label{rem:alpha-root}
	The deformations of Section~\ref{sect:deform} are valid for any $\alpha_j\in(a_j,b_j)$ (see Remark~\ref{rem:g-choice}), and it is only the exponential decay of the final jump conditions as $t\to\infty$ with fixed $\xi$ that requires $F_j(\xi,\alpha_j)=0$ to be satisfied accurately.	Writing $\alpha_j=\alpha_j(\xi)$ presumes that $F_j(\xi,\diamond)$ has a root in $(a_j,b_j)$ and fixes one such root for each $\xi$. We expect this root to exist, be unique, and depend smoothly on $\xi$ in each modulated region, but we do not prove this here. We observe these properties numerically for every example considered here.
\end{remark}

Denote 
\begin{equation*}
	\hat\Sigma_{j}(\alpha)=\begin{cases}
		(\alpha^2,b_j^2)\cup\bigcup_{k=j+1}^G(a_k^2,b_k^2),& j<G,\\
		(\alpha^2,b_G^2),& j=G,
	\end{cases}\quad \hat\Gamma_{j,k}(\alpha)=\begin{cases}
		(0,\alpha^2),& k=0,\\
		(b_{k+j-1}^2,a_{k+j}^2),& k=1,\ldots,G-j.
	\end{cases}
\end{equation*}
Once the modulation parameter is determined, we construct an appropriate $g$-function $\hat{\mathfrak{g}}$ in the $\zeta$-plane by considering the following RHP: 
\begin{rhp}\label{rhp:g}
	Find a function $\hat{\mathfrak{g}}$ with the following properties:
	\begin{itemize}
		\item[]\textbf{Analyticity:} $\hat{\mathfrak{g}}(\zeta)$ is analytic for $\zeta\in\mathbb{C}\setminus(-\infty,b_G^2]$, admitting continuous boundary values on $(-\infty,b_G^2)$.
		\item[]\textbf{Jump conditions:} The boundary values $\hat{\mathfrak{g}}_\pm(\zeta)=\lim_{\epsilon\to0^+}\hat{\mathfrak{g}}(\zeta\pm\im\epsilon)$ are related via
		\begin{alignat*}{2}
			\hat{\mathfrak{g}}_+(\zeta)+\hat{\mathfrak{g}}_-(\zeta)&=2\left(\xi\zeta^{1/2}-\zeta^{3/2}\right),&&\quad \zeta\in\hat\Sigma_{j}(\alpha_j),\\
			\hat{\mathfrak{g}}_+(\zeta)-\hat{\mathfrak{g}}_-(\zeta)&=\im\Omega_k(\xi),&&\quad \zeta\in\hat\Gamma_{j,k}(\alpha_j),\quad k=0,\ldots,G-j,\\
			\hat{\mathfrak{g}}_+(\zeta)+\hat{\mathfrak{g}}_-(\zeta)&=0,&&\quad \zeta\in(-\infty,0),
		\end{alignat*}
		where $\Omega_k(\xi)$ are real-valued constants.
		\item[]\textbf{Asymptotic condition (infinity):}
		\begin{equation*}
			\hat{\mathfrak{g}}(\zeta)=\OO(\zeta^{-1/2}),\quad \zeta\to\infty.
		\end{equation*}
		\item[]\textbf{Asymptotic condition (endpoints):}
		For each endpoint $c\in\left\{0,\alpha_j,a_{j+1},\ldots,a_G,b_j,\ldots,b_G\right\}$, $\hat{\mathfrak{g}}$ is bounded, i.e.,
		\begin{equation*}
			\hat{\mathfrak{g}}(\zeta)=\OO\left(1\right),\quad \zeta\to c^2.
		\end{equation*}
	\end{itemize}
\end{rhp}
To construct a solution to \rhref{rhp:g}, let $R_j(\zeta;\alpha_j)=R_j(\zeta)$ be the function satisfying
\begin{equation*}
	R_j(\zeta)^2= \begin{cases}\zeta(\zeta-\alpha_j^2)(\zeta-b_j^2)\prod_{k=j+1}^G(\zeta-a_k^2)(\zeta-b_k^2),&j<G,\\
		\zeta(\zeta-\alpha_j^2)(\zeta-b_G^2),&j=G,
	\end{cases}
\end{equation*}
with branch cuts along $(-\infty,0]\cup\mathrm{cl}(\hat\Sigma_{j}(\alpha_j))$ and the normalization condition $R_j(\zeta)=\zeta^{G-j+3/2}+\OO\left(\zeta^{G-j+1/2}\right)$ as $\zeta\to\infty$,
where the fractional powers are principal.
We define
\begin{equation}\label{eq:gfunc}
	\hat{\mathfrak{g}}(\zeta)=\frac{R_j(\zeta)}{2\pi\im}\int_{\hat\Sigma_{j}(\alpha_j)}\frac{2\sqrt{s}\left(\xi-s\right)}{R_j^+(s)}\frac{\df s}{s-\zeta} + \sum_{\ell=0}^{G-j}\frac{\Omega_\ell(\xi)R_j(\zeta)}{2\pi} \int_{\hat\Gamma_{j,\ell}(\alpha_j)} \frac{\df s}{R_j(s)(s - \zeta)},
\end{equation}
where the constants $\Omega_\ell(\xi)\in\real$ are chosen to ensure the required decay $\hat{\mathfrak{g}}(\zeta)=\OO(\zeta^{-1/2})$ as $\zeta\to\infty$. Expanding~\eqref{eq:gfunc} as $\zeta\to\infty$, this decay requires the moments of the two terms to cancel, which yields the linear system
\begin{equation}\label{eq:g-lin-sys}
	\sum_{\ell=0}^{G-j}\im\Omega_\ell(\xi) \int_{\hat\Gamma_{j,\ell}(\alpha_j)} \frac{s^k\df s}{R_j(s)}=-\int_{\hat\Sigma_{j}(\alpha_j)}\frac{2s^{k+\frac{1}{2}}\left(\xi-s\right)}{R_j^+(s)}\df s,\quad k=0,\ldots,G-j.
\end{equation}
Once the constants $\Omega_\ell(\xi)$ are determined, we numerically compute the function $\hat{\mathfrak{g}}$ using the method described in~\cite[Section 4.3]{RHISM}. That is, we evaluate~\eqref{eq:gfunc} via appropriate Gauss--Chebyshev quadrature rules.
\begin{lemma}\label{lem:invert}
	The $(G-j+1)\times(G-j+1)$ matrix defined by
	\begin{equation*}
		\bG=\left(\int_{\hat\Gamma_{j,\ell}(\alpha_j)} \frac{s^k\df s}{R_j(s)}\right)_{0\leq k,\ell\leq G-j}
	\end{equation*}
	is invertible.
\end{lemma}
The proof is adapted from that of \cite[Lemma 2]{ShenSW01}.
\begin{proof}
	For $s\in\hat\Gamma_{j,\ell}(\alpha_j)$, the function $R_j(s)$ is real valued and sign definite, so all entries of $\bG$ are real. Any real vector in the nullspace of $\bG^{\top}\in\real^{(G-j+1)\times(G-j+1)}$ corresponds to a  polynomial $q_{G-j}$ of degree at most $G-j$ with real coefficients such that 
	\begin{equation*}
		\int_{\hat\Gamma_{j,\ell}(\alpha_j)}\frac{q_{G-j}(s)}{R_j(s)}\df s=0,
	\end{equation*} 
	for $\ell=0,\ldots,G-j$. Because $R_j(s)$ is sign definite in each gap, $q_{G-j}$ has at least one zero in $\hat\Gamma_{j,\ell}(\alpha_j)$ for $\ell=0,\ldots,G-j$. Because $q_{G-j}$ has $G-j+1$ zeroes, it is identically zero, so the nullspace of $\bG^{\top}$ consists of only the zero vector.
\end{proof}
\begin{remark}\label{rem:basis}
	The linear system~\eqref{eq:g-lin-sys} is ill-conditioned due to the use of the monomial basis. As in \cite{EffSG}, we solve an equivalent but empirically well-conditioned linear system by replacing the monomials with a suitable basis of polynomials of degree $G-j$, each chosen to vanish at the midpoints of all but one of the gaps $\hat\Gamma_{j,k}(\alpha_j)$. That is, we consider the basis
	\begin{equation*}
		p_\ell(\zeta) = \prod_{k=0,k\neq\ell}^{G-j}\left(\zeta-\mu_k\right),\quad \ell=0,\ldots,G-j,
	\end{equation*}
	where $\mu_k$ denotes the midpoint of $\hat\Gamma_{j,k}(\alpha_j)$. We compute the integrals in this linear system via appropriate Gauss--Chebyshev quadrature rules.
\end{remark}
\begin{remark}\label{rem:g-choice}
	We use $\hat{\mathfrak g}$ rather than $\check{\mathfrak g}$ from Appendix~\ref{sect:alpha} because the latter exists only if $\alpha_j$ is computed exactly, whereas the subsequent deformations with $\hat{\mathfrak g}$ are valid for any $\alpha_j\in(a_j,b_j)$. In either case, the final jump conditions decay exponentially as $t\to\infty$ with fixed $\xi$ only if $\alpha_j$ is accurate.
\end{remark}

Now, denote
\begin{equation*}
	\hat\Sigma_{j,k}(\alpha)=\begin{cases}
		(\alpha^2,b_j^2),& k=0,\\
		(a_{k+j}^2,b_{k+j}^2),& k=1,\ldots,G-j.
	\end{cases}
\end{equation*}
To correct for the purely imaginary gap constants induced by $\hat{\mathfrak{g}}$, we introduce an auxiliary function $\hat{\mathfrak{h}}$ as in~\cite{RHISM}. That is, we seek a function $\hat{\mathfrak{h}}$ that solves the following scalar RHP:
\begin{rhp}\label{rhp:h}
	Find a function $\hat{\mathfrak{h}}$ with the following properties:
	\begin{itemize}
		\item[]\textbf{Analyticity:} $\hat{\mathfrak{h}}(\zeta)$ is analytic for $\zeta\in\mathbb{C}\setminus(-\infty,b_G^2]$, admitting continuous boundary values on $(-\infty,b_G^2)$.
		\item[]\textbf{Jump conditions:} The boundary values $\hat{\mathfrak{h}}_\pm(\zeta)=\lim_{\epsilon\to0^+}\hat{\mathfrak{h}}(\zeta\pm\im\epsilon)$ are related via
		\begin{alignat*}{2}
			\hat{\mathfrak{h}}_+(\zeta)-\hat{\mathfrak{h}}_-(\zeta)&=\log\left(\exp\left(-4\im t\Omega_\ell(\xi)\right)\right),&&\quad \zeta\in\hat\Gamma_{j,\ell}(\alpha_j),\quad \ell=0,\ldots,G-j,\\
			\hat{\mathfrak{h}}_+(\zeta)+\hat{\mathfrak{h}}_-(\zeta)&=A_k(\xi,t),&&\quad \zeta\in\hat\Sigma_{j,k}(\alpha_j),\quad k=0,\ldots,G-j,\\
			\hat{\mathfrak{h}}_+(\zeta)+\hat{\mathfrak{h}}_-(\zeta)&=0,&&\quad \zeta\in(-\infty,0),
		\end{alignat*}
		where $A_k(\xi,t)$ are real-valued constants and $\log$ denotes the principal logarithm:
		\begin{equation*}
			\log(\ex^{-4\im t\Omega_\ell}):=\im\operatorname{Arg}(\ex^{-4\im t\Omega_\ell}),\quad \operatorname{Arg}(\diamond)\in(-\pi,\pi].
		\end{equation*}
		\item[]\textbf{Asymptotic condition (infinity):}
		\begin{equation*}
			\hat{\mathfrak{h}}(\zeta)=\OO(\zeta^{-1/2}),\quad \zeta\to\infty.
		\end{equation*}		
		\item[]\textbf{Asymptotic condition (endpoints):}
		For each endpoint $c\in\left\{0,\alpha_j,a_{j+1},\ldots,a_G,b_j,\ldots,b_G\right\}$, $\hat{\mathfrak{h}}$ is bounded, i.e.,
		\begin{equation*}
			\hat{\mathfrak{h}}(\zeta)=\OO\left(1\right),\quad \zeta\to c^2.
		\end{equation*}
	\end{itemize}
\end{rhp}
Then,  
\begin{equation*}
	\hat{\mathfrak{h}}(\zeta)=\frac{R_j(\zeta)}{2\pi\im}\left(\sum_{k=0}^{G-j}\int_{\hat\Sigma_{j,k}(\alpha_j)}\frac{A_{k}(\xi,t)\df s}{R_j^+(s)(s-\zeta)} + \sum_{\ell=0}^{G-j} \int_{\hat\Gamma_{j,\ell}(\alpha_j)} \frac{\log\left(\exp\left(-4\im t\Omega_\ell(\xi)\right)\right)\df s}{R_j(s)(s - \zeta)}\right),
\end{equation*}
where the constants $A_{k}(\xi,t)\in\real$ are chosen to ensure the required decay $\hat{\mathfrak{h}}(\zeta)=\OO(\zeta^{-1/2})$ as $\zeta\to\infty$. The moment conditions result in the linear system
\begin{equation}\label{eq:hsys}
	\sum_{k=0}^{G-j}A_{k}(\xi,t)\int_{\hat\Sigma_{j,k}(\alpha_j)}\frac{s^i\df s}{R_j^+(s)}=-\sum_{\ell=0}^{G-j}\log\left(\exp\left(-4\im t\Omega_\ell(\xi)\right)\right) \int_{\hat\Gamma_{j,\ell}(\alpha_j)} \frac{s^i\df s}{R_j(s)},\quad i=0,\ldots,G-j.
\end{equation} 
\begin{lemma}
	The $(G-j+1)\times(G-j+1)$ matrix defined by
	\begin{equation*}
		\bH=\left(\int_{\hat\Sigma_{j,k}(\alpha_j)}\frac{s^i\df s}{R_j^+(s)}\right)_{0\leq i,k\leq G-j}
	\end{equation*}
	is invertible.
\end{lemma}
\begin{proof}
	Noting that for $s\in\hat\Sigma_{j,k}(\alpha_j)$, the function $R_j^+(s)$ is purely imaginary with sign-definite imaginary part, the result follows from the argument of Lemma~\ref{lem:invert} applied to $\bH^*$.
\end{proof}
This matrix suffers from the same conditioning issues as $\bG$ above. We again resolve this by using a basis of degree $G-j$ polynomials, each chosen to vanish at the midpoints of all but one of the bands.
That is, we compute the constants $A_{k}(\xi,t)$ using the basis
\begin{equation*}
	q_{\ell}(\zeta)=\prod_{k=0, k\neq \ell}^{G-j}(\zeta-\nu_k), \quad \ell=0,\ldots,G-j,
\end{equation*} 
where $\nu_k$ denotes the midpoint of $\hat\Sigma_{j,k}(\alpha_j)$. We compute the integrals in \eqref{eq:hsys} via Gauss--Chebyshev quadrature. Once the constants $A_k(\xi,t)$ are determined, we numerically compute the function $\hat{\mathfrak{h}}$ using the method described in~\cite[Section 4.3]{RHISM}. Finally, to obtain the necessary functions for the Riemann--Hilbert deformations valid in the (unfolded) $z$-plane, we define
\begin{equation*}
	\mathfrak{g}(z;\xi)=\begin{cases}
		\hat{\mathfrak{g}}(z^2),&\re(z)\geq0,\\
		-\hat{\mathfrak{g}}(z^2),&\re(z)<0,
	\end{cases}\qquad \mathfrak{h}(z;\xi,t)=\begin{cases}
		\hat{\mathfrak{h}}(z^2),&\re(z)\geq0,\\
		-\hat{\mathfrak{h}}(z^2),&\re(z)<0.
	\end{cases}
\end{equation*}
	
\section{Steepest descent deformations}\label{sect:deform}
In this section, we describe the steepest descent deformations that we perform on \rhref{rhp:mKdV} to solve the mKdV equation~\eqref{eq:mKdV}. The necessary modifications for the KdV equation~\eqref{eq:KdV} and \rhref{rhp:KdV} are discussed in Section~\ref{sect:kdv}.

Define
	\begin{equation*}
		\bJ_L(z;\xi,t)=\begin{pmatrix} 1 & 0 \\ \im r(z)\ex^{-8t\theta(z;\xi)} & 1\end{pmatrix},\quad \bJ_U(z;\xi,t)=\begin{pmatrix} 1 &  \im r(z)\ex^{8t\theta(z;\xi)} \\ 0 & 1\end{pmatrix}.
	\end{equation*}
To solve~\rhref{rhp:mKdV} in the rotated $z=-\im\lambda$ plane, we seek a $2\times2$ matrix-valued function $\bY(z;\xi,t)=\bY(z)$ satisfying
	\begin{alignat*}{2}
		\mathbf{Y}^+(z)&=\mathbf{Y}^-(z) \bJ_L(z;\xi,t),&&\quad z\in \Sigma_+,\qquad \theta(z;\xi):= \xi z - z^3,\\
		\mathbf{Y}^+(z)&=\mathbf{Y}^-(z)\bJ_U(z;\xi,t),&&\quad z\in \Sigma_-,\\
		\mathbf{Y}(z)&=\bI+\OO\left(z^{-1}\right),&&\quad z\to\infty,
	\end{alignat*}
	that is analytic elsewhere. 
	
	To describe the Riemann--Hilbert deformations, we assume that $\xi$ is within the $j$th modulated region, i.e., $\xi\in(\xi_{j,1},\xi_{j,2})$. For $\xi$ in an unmodulated region, local deformations around $\alpha_j$ are no longer needed, and the deformations around the intervals not containing $\alpha_j$ remain unchanged.
	
	We introduce open and disjoint disks $D_k$, $k=1,2,\ldots,G$, chosen so that $D_k$ encloses $[a_k,b_k]$ in its interior and let $D_{-k}$ be the analogue of $D_{k}$ for $[-b_k, -a_k]$. We also let $\Tilde D_j=\Tilde D_j(\alpha_j)$ be an open disk, disjoint from all $D_k$, $k=j+1,\ldots,G$, chosen such that $(\alpha_j,b_j]\subset\Tilde D_j$  and $\alpha_j\in\partial\Tilde D_j$. We denote its counterpart by $\Tilde D_{-j}$ and take all disk boundaries to be oriented counterclockwise.
	
\begin{figure}
	\centering
	\resizebox{\textwidth}{!}{%
		\begin{tikzpicture}[
			every node/.style={font=\small},
			arr/.style={postaction={decorate}, decoration={markings, mark=at position 0.55 with {\arrow{Stealth[scale=1.2]}}}},
			dot/.style={circle, fill=black, inner sep=1pt, minimum size=3pt}
			]
			\draw[dashed, gray] (-11.0,0) -- (11.0,0);
			
			\node[fill=white, inner sep=2pt] at (-11.0, 0) {$\dots$};
			
			\node[dot, label={[xshift=7pt]below:{$-b_{j+1}$}}] at (-10.0,0) {};
			\node[dot, label={[xshift=-7pt]below:{$-a_{j+1}$}}] at (-8.5,0) {};
			
			\draw[arr, thick] (-8.0, 0) arc (0:180:1.25) node[midway, above] {$\bL^{-1}$};
			\draw[arr, thick] (-10.5, 0) arc (180:360:1.25) node[midway, below] {$\bL$};
			\draw[arr, thick] (-10.0,0) -- node[above] {$\bT_U$} (-8.5,0);
			
			\node[dot, label={[xshift=7pt]below:{$-b_j$}}] at (-7.0,0) {};
			\node[dot, label={[xshift=6pt, yshift=-10pt]below:{$-\alpha_j$}}] at (-5.5,0) {};
			\node[dot, label=below:{$-a_j$}] at (-4.0,0) {};
			
			\draw[arr, thick] (-5.5, 0) arc (0:180:1.0) node[midway, above] {$\bL^{-1}$};
			\draw[arr, thick] (-7.5, 0) arc (180:360:1.0) node[midway, below] {$\bL$};
			
			\draw[arr, thick] (-7.0,0) -- node[above] {$\bT_U$} (-5.5,0);
			\draw[arr, thick] (-5.5,0) -- node[above] {$\bJ_U$} (-4.0,0);
			
			\draw[dashed, gray, thick] (-5.5,0) circle (0.35);
			
			\node[dot, label=below:{$-b_{j-1}$}] at (-2.5,0) {};
			\node[dot, label=below:{$-a_{j-1}$}] at (-1.0,0) {};
			\draw[arr, thick] (-2.5,0) -- node[above] {$\bJ_U$} (-1.0,0);
			
			\node[fill=white, inner sep=2pt] at (0, 0) {$\dots$};
			
			\node[dot, label=below:{$a_{j-1}$}] at (1.0,0) {};
			\node[dot, label=below:{$b_{j-1}$}] at (2.5,0) {};
			\draw[arr, thick] (1.0,0) -- node[above] {$\bJ_L$} (2.5,0);
			
			\node[dot, label=below:{$a_j$}] at (4.0,0) {};
			\node[dot, label={[xshift=-3pt, yshift=-10pt]below:{$\alpha_j$}}] at (5.5,0) {};
			\node[dot, label={[xshift=-7pt]below:{$b_j$}}] at (7.0,0) {};
			
			\draw[arr, thick] (4.0,0) -- node[above] {$\bJ_L$} (5.5,0);
			\draw[arr, thick] (5.5,0) -- node[above] {$\bT_L$} (7.0,0);
			
			\draw[arr, thick] (7.5, 0) arc (0:180:1.0) node[midway, above] {$\bU^{-1}$};
			\draw[arr, thick] (5.5, 0) arc (180:360:1.0) node[midway, below] {$\bU$};
			
			\draw[dashed, gray, thick] (5.5,0) circle (0.35);
			
			\node[dot, label={[xshift=7pt]below:{$a_{j+1}$}}] at (8.5,0) {};
			\node[dot, label={[xshift=-7pt]below:{$b_{j+1}$}}] at (10.0,0) {};
			
			\draw[arr, thick] (10.5, 0) arc (0:180:1.25) node[midway, above] {$\bU^{-1}$};
			\draw[arr, thick] (8.0, 0) arc (180:360:1.25) node[midway, below] {$\bU$};
			\draw[arr, thick] (8.5,0) -- node[above] {$\bT_L$} (10.0,0);
			
			\node[fill=white, inner sep=2pt] at (11.0, 0) {$\dots$};
			
		\end{tikzpicture}
	}
	\caption{Jump contours and matrices associated with $\bZ(z;\xi,t)$ near each interval.}
	\label{fig:deform-lens}
\end{figure}
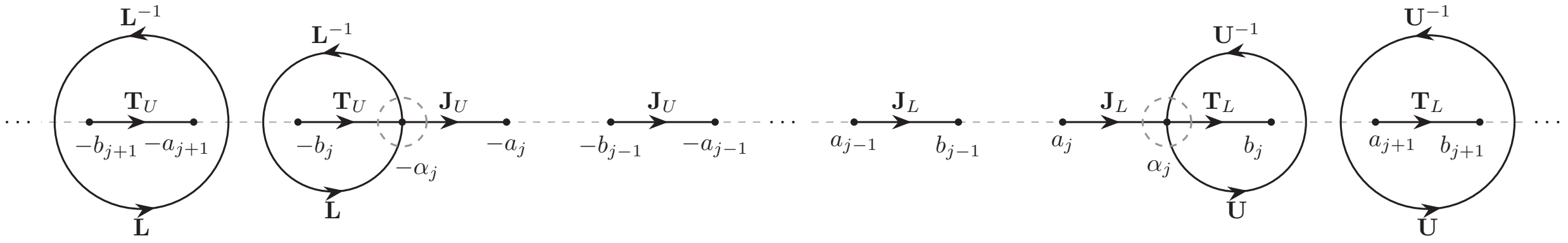

	Now, define
	\begin{equation*}
		\begin{alignedat}{2}
			\mathbf{T}_L(z;\xi,t) &= \begin{pmatrix} 0 &\frac{\im}{ r(z)}\mathrm{e}^{8t\theta(z;\xi)}\\ \mathrm{i} r(z)\mathrm{e}^{-8t\theta(z;\xi)} & 0\end{pmatrix}, 
			&\quad \mathbf{L}(z;\xi,t) &= \begin{pmatrix} 1 & 0 \\ -\frac{\mathrm{i}}{r(z)}\mathrm{e}^{-8t\theta(z;\xi)} & 1 \end{pmatrix},\\
			\mathbf{T}_U(z;\xi,t) &= \begin{pmatrix} 0 &\im r(z)\mathrm{e}^{8t\theta(z;\xi)}\\ \frac{\im}{ r(z)}\mathrm{e}^{-8t\theta(z;\xi)} & 0\end{pmatrix}, 
			&\quad \mathbf{U}(z;\xi,t) &= \begin{pmatrix} 1 & -\frac{\mathrm{i}}{r(z)}\mathrm{e}^{8t\theta(z;\xi)} \\ 0 & 1 \end{pmatrix},
		\end{alignedat}
	\end{equation*}
	corresponding to the canonical $UTU$ and $LTL$ factorizations, so
	\begin{equation*}
		\bJ_L=\bU\bT_L\bU,\quad \bJ_U=\bL\bT_U\bL.
	\end{equation*}
	We define $\bZ(z;\xi,t)=\bZ(z)$ by
	\begin{align*}
		\bZ(z) := \begin{cases}
			\vspace{0.5em}
			\bY(z)\bU(z;\xi,t)^{\mp1},&z\in \left(\Tilde D_j\cup\bigcup_{k=j+1}^G D_k\right) \cap \mathbb{C}^{\pm},\\
		\bY(z)\bL(z;\xi,t)^{\mp1},&z\in \left(\Tilde D_{-j}\cup\bigcup_{k=j+1}^G D_{-k}\right) \cap \mathbb{C}^{\pm},\\
		\bY(z),&\text{otherwise}.
		\end{cases}
	\end{align*}
Because  $r^+=-r^-$ along the branch cuts, $\bZ$ satisfies the jump conditions given in Figure~\ref{fig:deform-lens}.

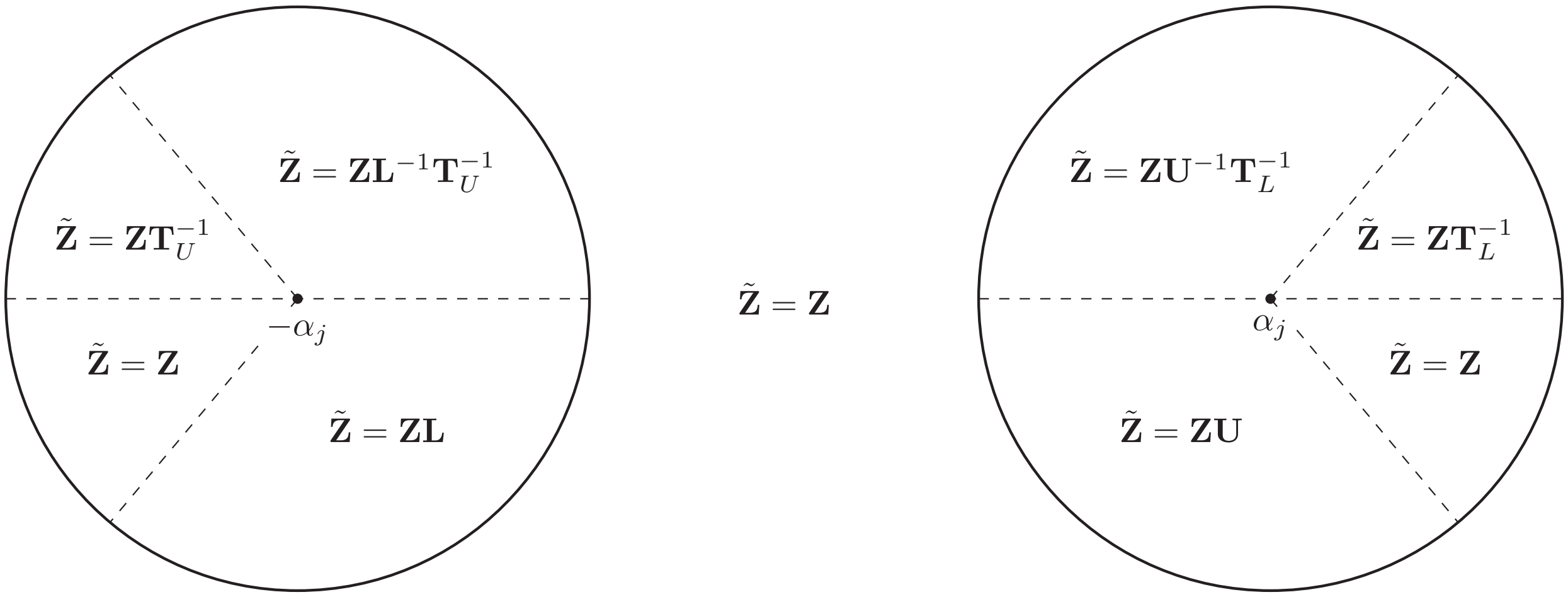
\begin{figure}
	\centering
	\resizebox{\textwidth}{!}{%
		\begin{tikzpicture}[
			every node/.style={font=\small},
			dot/.style={circle, fill=black, inner sep=1pt, minimum size=3pt}
			]
			
			\begin{scope}[shift={(-5,0)}]
				\draw[thick] (0,0) circle (3);
				
				\draw[dashed] (-3,0) -- (3,0);
				\draw[dashed] (0,0) -- (130:3);
				\draw[dashed] (0,0) -- (230:3);
				
				\node[dot, label={[fill=white, inner sep=1pt, yshift=-2pt]below:{$-\alpha_j$}}] at (0,0) {};
				
				\node at (160:1.8) {$\tilde{\bZ} = \bZ \bT_U^{-1}$};
				\node at (55:1.6) {$\tilde{\bZ} = \bZ \bL^{-1} \bT_U^{-1}$};
				\node at (-55:1.6) {$\tilde{\bZ} = \bZ \bL$};
				\node at (-160:1.8) {$\tilde{\bZ} = \bZ$};
			\end{scope}
			
			\node at (0,0) {$\tilde{\bZ} = \bZ$};
			
			\begin{scope}[shift={(5,0)}]
				\draw[thick] (0,0) circle (3);
				
				\draw[dashed] (-3,0) -- (3,0);
				\draw[dashed] (0,0) -- (50:3);
				\draw[dashed] (0,0) -- (-50:3);
				
				\node[dot, label={[fill=white, inner sep=1pt, yshift=-2pt]below:{$\alpha_j$}}] at (0,0) {};
				
				\node at (125:1.6) {$\tilde{\bZ} = \bZ \bU^{-1} \bT_L^{-1}$};
				\node at (20:1.8) {$\tilde{\bZ} = \bZ \bT_L^{-1}$};
				\node at (-20:1.8) {$\tilde{\bZ} = \bZ$};
				\node at (-125:1.6) {$\tilde{\bZ} = \bZ \bU$};
			\end{scope}
			
		\end{tikzpicture}
	}
	\caption{Local definitions of $\Tilde\bZ(z;\xi,t)$.}
	\label{fig:local-defn}
\end{figure}

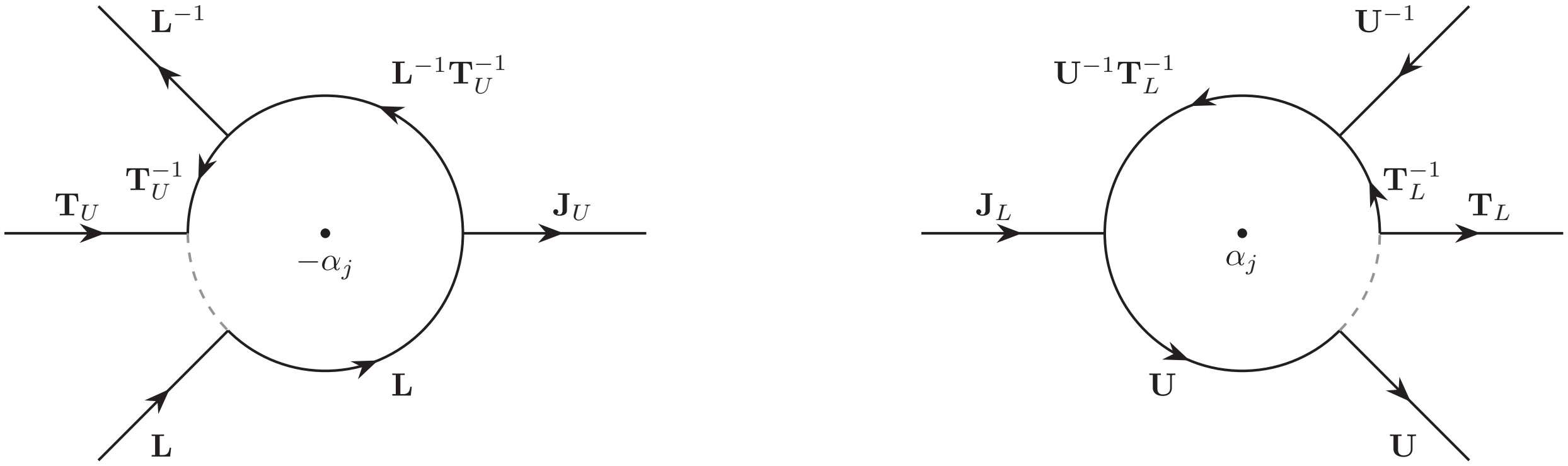
\begin{figure}
	\centering
	\resizebox{\textwidth}{!}{%
		\begin{tikzpicture}[
			every node/.style={font=\small},
			arr/.style={thick, postaction={decorate}, decoration={markings, mark=at position 0.55 with {\arrow{Stealth[scale=1.2]}}}},
			arcArr/.style={thick, postaction={decorate}, decoration={markings, mark=at position 0.5 with {\arrow{Stealth[scale=1.2]}}}},
			dot/.style={circle, fill=black, inner sep=1pt, minimum size=3pt}
			]
			
			\begin{scope}[shift={(-5,0)}]
				\node[dot, label=below:{$-\alpha_j$}] at (0,0) {};
				
				\draw[arr] (-3.5,0) -- (-1.5,0) node[pos=0.4, above] {$\bT_U$};
				\draw[arr] (1.5,0) -- (3.5,0) node[pos=0.6, above] {$\bJ_U$};
				
				\draw[arr] (135:1.5) -- (135:3.5) node[pos=0.7, above right] {$\bL^{-1}$};
				\draw[arr] (225:3.5) -- (225:1.5) node[pos=0.3, below right] {$\bL$};
				
				\draw[arcArr] (0:1.5) arc (0:135:1.5) node[midway, above right] {$\bL^{-1}\bT_U^{-1}$};
				\draw[arcArr] (135:1.5) arc (135:180:1.5) node[midway, left] {$\bT_U^{-1}$};
				\draw[arcArr] (225:1.5) arc (225:360:1.5) node[midway, below right] {$\bL$};
				
				\draw[dashed, gray, thick] (180:1.5) arc (180:225:1.5);
			\end{scope}
			
			\begin{scope}[shift={(5,0)}]
				\node[dot, label=below:{$\alpha_j$}] at (0,0) {};
				
				\draw[arr] (-3.5,0) -- (-1.5,0) node[pos=0.4, above] {$\bJ_L$};
				\draw[arr] (1.5,0) -- (3.5,0) node[pos=0.6, above] {$\bT_L$};
				
				\draw[arr] (45:3.5) -- (45:1.5) node[pos=0.3, above left] {$\bU^{-1}$};
				\draw[arr] (315:1.5) -- (315:3.5) node[pos=0.7, below left] {$\bU$};
				
				\draw[arcArr] (0:1.5) arc (0:45:1.5) node[midway, right] {$\bT_L^{-1}$};
				\draw[arcArr] (45:1.5) arc (45:180:1.5) node[midway, above left] {$\bU^{-1}\bT_L^{-1}$};
				\draw[arcArr] (180:1.5) arc (180:315:1.5) node[midway, below left] {$\bU$};
				
				\draw[dashed, gray, thick] (315:1.5) arc (315:360:1.5);
			\end{scope}
			
		\end{tikzpicture}
	}
	\caption{Jump contours and matrices associated with $\Tilde\bZ(z;\xi,t)$ near $\pm\alpha_j$.}
	\label{fig:local-jumps2}
\end{figure}

To move the jump conditions away from the singularities at $\pm\alpha_j$, we solve the RHP for $\bZ$ locally. That is, we define a new function $\Tilde\bZ(z;\xi,t)$ in the circles around $\pm\alpha_j$ according to Figure~\ref{fig:local-defn} and set $\Tilde\bZ=\bZ$ outside of these circles. 
Then, $\Tilde\bZ$ satisfies the jump conditions given in Figure~\ref{fig:local-jumps2} near $\pm\alpha_j$ and the same jump conditions as $\bZ$ elsewhere.

To remove the exponential growth, denote 
\begin{equation*}
	\bP(z;\xi,t)=\ex^{\left(4t\mathfrak{g}(z;\xi)+\mathfrak{h}(z;\xi,t)\right)\sigma_3},\quad \bQ(z;\xi,t)=\ex^{4t\theta(z;\xi)\sigma_3},\quad \sigma_3=\begin{pmatrix}
		1&0\\0&-1
	\end{pmatrix}.
\end{equation*}
Now, define $\bS(z;\xi,t)=\bS(z)$ by
\begin{equation*}
\bS:=\begin{cases}
	\Tilde\bZ\bQ,\quad \text{inside the circles centered at }\pm\alpha_j,\\
	\Tilde\bZ\bP,\quad \text{otherwise}.
\end{cases}
\end{equation*}
Then, $\bS$ satisfies the jump conditions given in Figure~\ref{fig:all-jumps2}.
\begin{figure}
	\centering
	\resizebox{\textwidth}{!}{%
		\begin{tikzpicture}[
			every node/.style={font=\small},
			arr/.style={postaction={decorate}, decoration={markings, mark=at position 0.55 with {\arrow{Stealth[scale=1.2]}}}},
			dot/.style={circle, fill=black, inner sep=1pt, minimum size=3pt}
			]
			\draw[dashed, gray] (-11.5,0) -- (11.5,0);
			
			\node[fill=white, inner sep=2pt] at (-11.5, 0) {$\dots$};
			
			\draw[arr, thick] (-8.0, 0) arc (0:180:1.25);
			\draw[arr, thick] (-10.5, 0) arc (180:360:1.25);
			\draw[arr, thick] (-10.0,0) -- (-8.5,0);
			
			\node at (-9.25, 1.55) {$\bP^{-1}\bL^{-1}\bP$};
			\node at (-9.25, -1.55) {$\bP^{-1}\bL\bP$};
			\node at (-9.25, 0.25) {$\bP_-^{-1}\bT_U\bP_+$};
			
			\node[dot] at (-10.0,0) {}; \node at (-9.95, -0.3) {$-b_{j+1}$};
			\node[dot] at (-8.5,0) {};  \node at (-8.53, -0.3) {$-a_{j+1}$};
			
			\draw[arr, thick] (-5.56, 0) arc (0:180:1.0);
			\draw[arr, thick] (-7.56, 0) arc (180:360:1.0);
			\draw[arr, thick] (-7.0,0) -- (-5.5,0);
			\draw[arr, thick] (-5.5,0) -- (-4.0,0);
			
			\node at (-6.5, 1.35) {$\bP^{-1}\bL^{-1}\bP$};
			\node at (-6.5, -1.35) {$\bP^{-1}\bL\bP$};
			\node at (-6.55, 0.42) {$\bP_-^{-1}\bT_U\bP_+$};
			\node at (-4.3, 0.25) {$\bP_-^{-1}\bJ_U\bP_+$};
			
			\node[dot] at (-7.0,0) {};  \node at (-7.0, -0.4) {$-b_j$};
			\node[dot] at (-4.0,0) {};  \node at (-4.0, -0.4) {$-a_j$};
			
			\draw[arr, thick] (-2.5,0) -- (-1.0,0);
			\node at (-1.75, 0.25) {$\bP_-^{-1}\bJ_U\bP_+$};
			
			\node[dot] at (-2.5,0) {};  \node at (-2.5, -0.4) {$-b_{j-1}$};
			\node[dot] at (-1.0,0) {};  \node at (-1.0, -0.4) {$-a_{j-1}$};
			
			\node[fill=white, inner sep=2pt] at (0, 0) {$\dots$};
			
			\draw[arr, thick] (1.0,0) -- (2.5,0);
			\node at (1.75, 0.25) {$\bP_-^{-1}\bJ_L\bP_+$};
			
			\node[dot] at (1.0,0) {};   \node at (1.0, -0.4) {$a_{j-1}$};
			\node[dot] at (2.5,0) {};   \node at (2.5, -0.4) {$b_{j-1}$};
			
			\draw[arr, thick] (4.0,0) -- (5.5,0);
			\draw[arr, thick] (5.5,0) -- (7.0,0);
			\draw[arr, thick] (7.5, 0) arc (0:180:1.0);
			\draw[arr, thick] (5.5, 0) arc (180:360:1.0);
			
			\node at (4.3, 0.25) {$\bP_-^{-1}\bJ_L\bP_+$};
			\node at (6.55, 0.45) {$\bP_-^{-1}\bT_L\bP_+$};
			\node at (6.5, 1.35) {$\bP^{-1}\bU^{-1}\bP$};
			\node at (6.5, -1.35) {$\bP^{-1}\bU\bP$};
			
			\node[dot] at (4.0,0) {};   \node at (4.0, -0.4) {$a_j$};
			\node[dot] at (7.0,0) {};   \node at (7.0, -0.4) {$b_j$};
			
			\draw[arr, thick] (10.5, 0) arc (0:180:1.25);
			\draw[arr, thick] (8.0, 0) arc (180:360:1.25);
			\draw[arr, thick] (8.5,0) -- (10.0,0);
			
			\node at (9.25, 1.55) {$\bP^{-1}\bU^{-1}\bP$};
			\node at (9.25, -1.55) {$\bP^{-1}\bU\bP$};
			\node at (9.25, 0.25) {$\bP_-^{-1}\bT_L\bP_+$};
			
			\node[dot] at (8.5,0) {};   \node at (8.5, -0.4) {$a_{j+1}$};
			\node[dot] at (10.0,0) {};  \node at (10.0, -0.4) {$b_{j+1}$};
			
			\node[fill=white, inner sep=2pt] at (11.5, 0) {$\dots$};
			
			\draw[thick, fill=white] (-5.5,0) circle (0.4);
			\node[dot, label={[xshift=6pt, yshift=-10pt]below:{$-\alpha_j$}}] at (-5.5,0) {};
			
			\draw[thick, fill=white] (5.5,0) circle (0.4);
			\node[dot] at (5.5,0) {};
			\node at (5.5, -0.7) {$\alpha_j$};
			
		\end{tikzpicture}
	}
	\resizebox{\textwidth}{!}{%
		\begin{tikzpicture}[
			every node/.style={font=\small},
			arcArr/.style={thick, postaction={decorate}, decoration={markings, mark=at position 0.5 with {\arrow{Stealth[scale=1.2]}}}},
			dot/.style={circle, fill=black, inner sep=1pt, minimum size=3pt}
			]
			
			\begin{scope}[shift={(-5,0)}]
				\node[dot] at (0,0) {};
				\node[below=2pt] at (0,0) {$-\alpha_j$};
				
				\draw[thick] (-3.5,0) -- (-1.5,0); 
				\draw[thick] (1.5,0) -- (3.5,0);  
				\draw[thick] (135:1.5) -- (135:3.5); 
				\draw[thick] (225:1.5) -- (225:3.5); 
				
				\draw[arcArr] (0:1.5) arc (0:135:1.5);
				\draw[arcArr] (135:1.5) arc (135:180:1.5);
				\draw[arcArr] (180:1.5) arc (180:225:1.5);
				\draw[arcArr] (225:1.5) arc (225:360:1.5);
				
				\node at (-2.6, 1.0) {$\bP_+^{-1}\bT_U^{-1}\bQ$};
				\node at (1.8, 1.5) {$\bP_+^{-1}\bL^{-1}\bT_U^{-1}\bQ$};
				\node at (-2.6, -1.0) {$\bP_-^{-1}\bQ$};
				\node at (1.8, -1.5) {$\bP_-^{-1}\bL\bQ$};
			\end{scope}
			
			\begin{scope}[shift={(5,0)}]
				\node[dot] at (0,0) {};
				\node[below=2pt] at (0,0) {$\alpha_j$};
				
				\draw[thick] (-3.5,0) -- (-1.5,0); 
				\draw[thick] (1.5,0) -- (3.5,0);  
				\draw[thick] (45:1.5) -- (45:3.5); 
				\draw[thick] (315:1.5) -- (315:3.5); 
				
				\draw[arcArr] (0:1.5) arc (0:45:1.5);
				\draw[arcArr] (45:1.5) arc (45:180:1.5);
				\draw[arcArr] (180:1.5) arc (180:315:1.5);
				\draw[arcArr] (315:1.5) arc (315:360:1.5);
				
				\node at (-1.8, 1.5) {$\bP_+^{-1}\bU^{-1}\bT_L^{-1}\bQ$};
				\node at (2.6, 1.0) {$\bP_+^{-1}\bT_L^{-1}\bQ$};
				\node at (-1.8, -1.5) {$\bP_-^{-1}\bU\bQ$};
				\node at (2.6, -1.0) {$\bP_-^{-1}\bQ$};
			\end{scope}
			
		\end{tikzpicture}
	}
	\caption{Jump contours and matrices associated with $\bS(z;\xi,t)$.}
	\label{fig:all-jumps2}
\end{figure}
These jump conditions can be written in terms of the function
\begin{equation*}
	\phi(z;\xi,t)=4t\left(\mathfrak{g}(z;\xi)-\theta(z;\xi)\right)+\mathfrak{h}(z;\xi,t),
\end{equation*}
which is controlled at the singularities $\pm\alpha_j$. On the appropriate contours, we have
\begin{equation*}
\begin{alignedat}{2}
	\bP^{-1}_-\bT_L\bP_+&=\begin{pmatrix} 0 &\frac{\im}{ \ex^{A_k(\xi,t)}r}\\ \im\ex^{A_k(\xi,t)} r & 0\end{pmatrix},&\quad
	\bP^{-1}\bU\bP&=\begin{pmatrix} 1 & -\frac{\mathrm{i}}{r}\mathrm{e}^{-2\phi} \\ 0 & 1 \end{pmatrix},\\
	\bP^{-1}_-\bJ_L\bP_+&=\begin{pmatrix} 1 & 0 \\ \im r\ex^{\phi_++\phi_-} & 1\end{pmatrix},&\quad
	\bP^{-1}_+\bT_L^{-1}\bQ&=\begin{pmatrix} 0 &-\frac{\im}{r}\ex^{-\phi_+}\\ -\im r\ex^{\phi_+} & 0\end{pmatrix},\\
	\bP^{-1}_+\bU^{-1}\bT_L^{-1}\bQ&=\begin{pmatrix} \ex^{-\phi_+} &-\frac{\im}{r}\ex^{-\phi_+}\\ -\im r\ex^{\phi_+} & 0\end{pmatrix},&\quad
	\bP^{-1}_-\bU\bQ&=\begin{pmatrix} \ex^{-\phi_-} &-\frac{\im}{r}\ex^{-\phi_-}\\ 0 & \ex^{\phi_-}\end{pmatrix}.
\end{alignedat}
\end{equation*}
Thus, all jump conditions of the function $\bS$ are controlled, and we will solve the corresponding RHP numerically.
\section{Numerical implementation}
\subsection{Solution procedure}
While the jump conditions in the RHP describing $\bS$ are controlled, the nonlocal jump conditions $\bP^{-1}_-\bT_L\bP_+$ and $\bP^{-1}_-\bT_U\bP_+$ cannot approach the identity in any regime. To obtain uniform accuracy as in \cite[Chapter 7]{trogsworldllc}, we implement a two-stage solution procedure that first solves for these jump conditions via the fast method of~\cite{EffSG} and then solves for the remaining jump conditions via the method of~\cite{Olver2012}. That is, we first solve for a matrix-valued function
$\bDelta(z;\xi,t)=\bDelta(z)$ with jump conditions pictured in Figure~\ref{fig:delta-jumps}, along with the normalization $\bDelta(z)\to \mathbf{I}$ as $z\to\infty$.
\begin{figure}
	\centering
	\resizebox{\textwidth}{!}{%
		\begin{tikzpicture}[
			every node/.style={font=\small},
			arr/.style={postaction={decorate}, decoration={markings, mark=at position 0.55 with {\arrow{Stealth[scale=1.2]}}}},
			dot/.style={circle, fill=black, inner sep=1pt, minimum size=3pt}
			]
			\draw[dashed, gray] (-11.5,0) -- (11.5,0);
			
			\node[fill=white, inner sep=2pt] at (-11.5, 0) {$\dots$};
			
			\draw[arr, thick] (-8.0, 0) arc (0:180:1.25);
			\draw[arr, thick] (-10.5, 0) arc (180:360:1.25);
			\draw[arr, thick] (-10.0,0) -- (-8.5,0);
			
			\node at (-9.25, 1.55) {$\bP^{-1}\bL^{-1}\bP$};
			\node at (-9.25, -1.55) {$\bP^{-1}\bL\bP$};
			\node at (-9.25, 0.25) {$\bP_-^{-1}\bT_U\bP_+$};
			
			\node[dot] at (-10.0,0) {}; \node at (-9.95, -0.3) {$-b_{j+1}$};
			\node[dot] at (-8.5,0) {};  \node at (-8.53, -0.3) {$-a_{j+1}$};
			
			\draw[arr, thick] (-7.0,0) -- (-5.5,0);
			
			\node at (-6.25, 0.25) {$\bP_-^{-1}\bT_U\bP_+$};
			
			\node[dot] at (-7.0,0) {};  \node at (-7.0, -0.4) {$-b_j$};
			\node[dot] at (-5.5,0) {};  \node at (-5.5, -0.4) {$-\alpha_j$};
			\node[dot] at (-4.0,0) {};  \node at (-4.0, -0.4) {$-a_j$};
			
			\draw[arr, thick] (-2.5,0) -- (-1.0,0);
			\node at (-1.75, 0.25) {$\bP_-^{-1}\bJ_U\bP_+$};
			
			\node[dot] at (-2.5,0) {};  \node at (-2.5, -0.4) {$-b_{j-1}$};
			\node[dot] at (-1.0,0) {};  \node at (-1.0, -0.4) {$-a_{j-1}$};
			
			\node[fill=white, inner sep=2pt] at (0, 0) {$\dots$};
			
			\draw[arr, thick] (1.0,0) -- (2.5,0);
			\node at (1.75, 0.25) {$\bP_-^{-1}\bJ_L\bP_+$};
			
			\node[dot] at (1.0,0) {};   \node at (1.0, -0.4) {$a_{j-1}$};
			\node[dot] at (2.5,0) {};   \node at (2.5, -0.4) {$b_{j-1}$};
			
			\node[dot] at (4.0,0) {};   \node at (4.0, -0.4) {$a_j$};
			
			\draw[arr, thick] (5.5,0) -- (7.0,0);
			\node at (6.25, 0.25) {$\bP_-^{-1}\bT_L\bP_+$};
			
			\node[dot] at (5.5,0) {};   \node at (5.5, -0.4) {$\alpha_j$};
			\node[dot] at (7.0,0) {};   \node at (7.0, -0.4) {$b_j$};
			
			\draw[arr, thick] (10.5, 0) arc (0:180:1.25);
			\draw[arr, thick] (8.0, 0) arc (180:360:1.25);
			\draw[arr, thick] (8.5,0) -- (10.0,0);
			
			\node at (9.25, 1.55) {$\bP^{-1}\bU^{-1}\bP$};
			\node at (9.25, -1.55) {$\bP^{-1}\bU\bP$};
			\node at (9.25, 0.25) {$\bP_-^{-1}\bT_L\bP_+$};
			
			\node[dot] at (8.5,0) {};   \node at (8.5, -0.4) {$a_{j+1}$};
			\node[dot] at (10.0,0) {};  \node at (10.0, -0.4) {$b_{j+1}$};
			
			\node[fill=white, inner sep=2pt] at (11.5, 0) {$\dots$};
			
		\end{tikzpicture}
	}
	\caption{Jump contours and matrices associated with $\bDelta(z;\xi,t)$.}
	\label{fig:delta-jumps}
\end{figure}

Once $\bDelta$ is obtained, we define $\Tilde\bS(z;\xi,t)=\Tilde\bS(z)$ by
\begin{equation}\label{eq:outer_deform}
	\Tilde\bS:=\begin{cases}
		\bS,&\text{inside the circles centered at }\pm\alpha_j,\\
		\bS\bDelta^{-1}, &\text{otherwise}.
	\end{cases}
\end{equation}
Then, $\Tilde{\bS}$ satisfies the jump conditions given in Figure~\ref{fig:Stilde-jumps}.
\begin{figure}
	\centering
	\resizebox{\textwidth}{!}{%
	\begin{tikzpicture}[
		every node/.style={font=\small},
		arr/.style={postaction={decorate}, decoration={markings, mark=at position 0.55 with {\arrow{Stealth[scale=1.2]}}}},
		arr pos/.style={postaction={decorate}, decoration={markings, mark=at position #1 with {\arrow{Stealth[scale=1.2]}}}},
		dot/.style={circle, fill=black, inner sep=1pt, minimum size=3pt}
		]
		\draw[dashed, gray] (-14,0) -- (14,0);
		
		\def\R{1.5}
		
		\node[dot, label=below:{$-b_j$}] at (-9.5,0) {};
		\node[dot, label=below:{$-\alpha_j$}] at (-5.5,0) {};
		\node[dot, label=below:{$-a_j$}] at (-1.5,0) {};
		
		\begin{scope}[shift={(-5.5,0)}]
			\draw[arr, thick] (\R, 0) arc (0:90:\R) node[midway, above right=1pt] {$\bDelta \bP_+^{-1} \bL^{-1} \bT_U^{-1} \bQ$};
			\draw[arr, thick] (0, \R) arc (90:180:\R) node[midway, above left=1pt] {$\bDelta \bP_+^{-1} \bT_U^{-1} \bQ$};
			\draw[arr, thick] (-\R, 0) arc (180:270:\R) node[midway, below left=1pt] {$\bDelta \bP_-^{-1} \bQ$};
			\draw[arr, thick] (0, -\R) arc (270:360:\R) node[midway, below right=1pt] {$\bDelta \bP_-^{-1} \bL \bQ$};
			
			\draw[arr pos=0.4495, thick] (0, \R) .. controls (-1, 4.5) and (-6, 4.5) .. node[pos=0.4495, above=3pt] {$\bDelta \bP^{-1} \bL^{-1} \bP \bDelta^{-1}$} (-6, 0);
			\draw[arr pos=0.5505, thick] (-6, 0) .. controls (-6, -4.5) and (-1, -4.5) .. node[pos=0.5505, below=3pt] {$\bDelta \bP^{-1} \bL \bP \bDelta^{-1}$} (0, -\R);
		\end{scope}
		
		\draw[arr, thick] (-4.0, 0) -- node[above=2pt] {$\bDelta \bP_-^{-1} \bJ_U \bP_+ \bDelta^{-1}$} (-1.5, 0);
		
		\node[dot, label=below:{$a_j$}] at (1.5,0) {};
		\node[dot, label=below:{$\alpha_j$}] at (5.5,0) {};
		\node[dot, label=below:{$b_j$}] at (9.5,0) {};
		
		\draw[arr, thick] (1.5, 0) -- node[above=2pt] {$\bDelta \bP_-^{-1} \bJ_L \bP_+ \bDelta^{-1}$} (4.0, 0);
		
		\begin{scope}[shift={(5.5,0)}]
			\draw[arr, thick] (\R, 0) arc (0:90:\R) node[midway, above right=1pt] {$\bDelta \bP_+^{-1} \bT_L^{-1} \bQ$};
			\draw[arr, thick] (0, \R) arc (90:180:\R) node[midway, above left=1pt] {$\bDelta \bP_+^{-1} \bU^{-1} \bT_L^{-1} \bQ$};
			\draw[arr, thick] (-\R, 0) arc (180:270:\R) node[midway, below left=1pt] {$\bDelta \bP_-^{-1} \bU \bQ$};
			\draw[arr, thick] (0, -\R) arc (270:360:\R) node[midway, below right=1pt] {$\bDelta \bP_-^{-1} \bQ$};
			
			\draw[arr pos=0.5505, thick] (6, 0) .. controls (6, 4.5) and (1, 4.5) .. node[pos=0.5505, above=3pt] {$\bDelta \bP^{-1} \bU^{-1} \bP \bDelta^{-1}$} (0, \R);
			\draw[arr pos=0.4495, thick] (0, -\R) .. controls (1, -4.5) and (6, -4.5) .. node[pos=0.4495, below=3pt] {$\bDelta \bP^{-1} \bU \bP \bDelta^{-1}$} (6, 0);
		\end{scope}
		
	\end{tikzpicture}
	}
	\caption{Jump contours and matrices associated with $\Tilde\bS(z;\xi,t)$.}
	\label{fig:Stilde-jumps}
\end{figure}
All nonlocal jump conditions tend to the identity as $t\to\infty$ for fixed $\xi$, so we solve for $\Tilde{\bS}$ with uniform accuracy via the method of~\cite{Olver2012,trogsworldllc}.

\subsection{Endpoint asymptotics and series expansions}
\subsubsection{The limiting RHP for $\bDelta$}\label{sect:frames}
For $k\neq j$, the jump conditions on $(-b_k,-a_k)$, $(a_k,b_k)$, and $\partial D_{\pm k}$ are incorporated into the numerical method in the manner described in~\cite{EffSG}. Because $r$ is analytic around $\alpha_j$ and has square-root or inverse-square-root endpoint behavior at $b_j$ according to $\mathfrak{b}_j=\pm\frac{1}{2}$,
the jump conditions on $(-b_j,-\alpha_j),(\alpha_j,b_j)$ must be treated differently. To illustrate the singularity structure that appears in this case, we repeat the calculation of~\cite[Section 1.2]{EffSG} for a toy problem on $\Gamma = \Gamma_1 \cup \Gamma_2$ where $\Gamma_1$, $\Gamma_2$ are disjoint, $\Gamma_1 = [-1,1]$ is oriented from $z=-1$ to $z=1$, and
\begin{align*}
	\bJ|_{\Gamma_1}(z) = \begin{pmatrix} 0 & \im h(z) \\ \im /h(z) & 0 \end{pmatrix}, \quad h(z) = \sqrt{2-z}\sqrt{z+1}.
\end{align*}
Suppose that
\begin{align*}
	\bY^+(z) = \bY^-(z) \bJ(z), \quad z \in \Gamma,
\end{align*}
with boundary values that are continuous away from $z=\pm1$, and that
\begin{align*}
	\bY(z)&=\begin{pmatrix}\OO\left(|z-1|^{-1/4}\right) & \OO\left(|z-1|^{-1/4}\right)\\ \OO\left(|z-1|^{-1/4}\right) & \OO\left(|z-1|^{-1/4}\right)\end{pmatrix},\quad z\to1,\\
	\bY(z)&=\begin{pmatrix}\OO\left(|z+1|^{-1/2}\right) & \OO(1)\\ \OO\left(|z+1|^{-1/2}\right) & \OO(1)\end{pmatrix},\quad z\to-1.
\end{align*}
Making the solution ansatz
\begin{align}\label{eq:ansatz}
	\bY(z) = \bI + \mathcal C_{\Gamma} \bU(z), \quad \mathcal C_{\Gamma}\bU(z) = \frac{1}{2 \pi \im} \int_{\Gamma} \frac{\bU(\zeta)}{\zeta - z} \df \zeta,
\end{align}
yields the singular integral equation
\begin{align}\label{eq:sing_int_eqn}
	\cC_{\Gamma}^+\bU(z) - \cC_{\Gamma}^- \bU(z) \bJ(z) = \bJ(z) - \bI, \quad z \in \Gamma.
\end{align}
To find the singularity structure of $\bU$, we construct a local solution at each endpoint. Near $z=1$, $h$ is analytic, so we factorize
\begin{equation*}
\bJ|_{\Gamma_1}(z) = \bQ_R(z) a_R^+(z)^{\sigma_3} a_R^-(z)^{-\sigma_3}\bQ_R(z)^{-1}, \quad \bQ_R(z) = \frac{1}{\sqrt{2}} \begin{pmatrix} h(z) & -h(z) \\1&1\end{pmatrix}, \quad a_R(z) =\sqrt[4]{z-1},
\end{equation*}
where $\sqrt[4]{\diamond}$ denotes the principal quarter root, analytic on $\compl\setminus(-\infty,0]$. Thus,
\begin{equation*}
\bPhi(z)=a_R(z)^{\sigma_3} \bQ_R(z)^{-1}=\frac{1}{\sqrt{2}}
\begin{pmatrix}\vspace{0.2em}
	\frac{a_R(z)}{h(z)} &a_R(z)\\
	\frac{-1}{a_R(z)h(z)} &\frac{1}{a_R(z)}
\end{pmatrix},
\end{equation*}
is a local solution to the RHP near $z=1$. For $\epsilon$ small, define
\begin{align*}
	\widehat{\bY}_R(z) = \begin{cases} \bY(z) & |z-1|> \epsilon,\\
		\bY(z) \boldsymbol{\Phi}(z)^{-1} & |z-1|< \epsilon,\end{cases}
\end{align*}
which will be an analytic function near $z = 1$.  We find the representation
\begin{align*}
	\bY(z) = \widehat{\bY}_R(z) \bPhi(z),
\end{align*}
for $z$ near $z = 1$.  To back out the behavior of $\bU$, we use the Plemelj lemma,
\begin{align*}
	\bU(z) =  \bY^+(z) -  \bY^-(z) = \im\widehat{\bY}_R(z)
\begin{pmatrix}\vspace{0.2em}
	\frac{\sqrt[4]{1-z}}{h(z)} &\sqrt[4]{1-z}\\
	\frac{1}{\sqrt[4]{1-z}h(z)} &\frac{-1}{\sqrt[4]{1-z}}
\end{pmatrix}, \quad 1-\epsilon<z<1.
\end{align*}
Near $z=-1$, a local solution can be constructed in the same manner as~\cite[Section 1.2]{EffSG}. Define
\begin{equation*}
	\ell(z)=\sqrt[4]{2-z}\sqrt[4]{-z-1}, \qquad \bL(z)=\ell(z)^{-\sigma_3}.
\end{equation*}
For $-1<z<2$, the boundary values satisfy $\ell^+(z)\ell^-(z)=h(z)$, so
\begin{equation*}
	\bL^-(z)\bJ|_{\Gamma_1}(z)\bL^+(z)^{-1}
	=\begin{pmatrix}
		0 & \frac{\im h(z)}{\ell^+(z)\ell^-(z)}\\
		\frac{\im\ell^+(z)\ell^-(z)}{h(z)} & 0
	\end{pmatrix}
	=\begin{pmatrix}0&\im\\\im&0\end{pmatrix},\quad -1<z<1.
\end{equation*}
Then, we factorize
\begin{equation*}
	\begin{pmatrix}0&\im\\\im&0\end{pmatrix}=\bQ_L a_L^-(z)^{-\sigma_3}a_L^+(z)^{\sigma_3}\bQ_L^{-1}, \quad \bQ_L=\frac{1}{\sqrt{2}}\begin{pmatrix}1&-1\\1&1\end{pmatrix}, \quad a_L(z)=\frac{\sqrt[4]{2-z}}{\sqrt[4]{-z-1}}.
\end{equation*}
Thus, a local solution satisfying $\bPsi^+=\bPsi^-\bJ|_{\Gamma_1}$ near $z=-1$ is
\begin{equation*}
	\bPsi(z)=a_L(z)^{\sigma_3}\bQ_L^{-1}\bL(z)
	=\frac{1}{\sqrt{2}}\begin{pmatrix}
		\frac{1}{\sqrt{-z-1}} & \sqrt{2-z}\\
		-\frac{1}{\sqrt{2-z}} & \sqrt{-z-1}
	\end{pmatrix}.
\end{equation*}
Defining $\widehat{\bY}_L$ analogously, we now have
\begin{equation*}
	\bU(z) =  \bY^+(z) -  \bY^-(z) = \im\sqrt{2}\widehat{\bY}_L(z) \begin{pmatrix}
		\frac{1}{\sqrt{1+z}} & 0 \\
		0 & -\sqrt{1+z} \\
	\end{pmatrix}, \quad -1<z<-1+\epsilon,
\end{equation*}
where $\widehat{\bY}_L$ is analytic. 

To patch together these local solutions, denote by $\bu_1$ the first column of $\bU$, and consider the function $\bb(z)=\sqrt[4]{1-z}\sqrt{z+1}\bu_1(z)$ for $-1<z<1$. The endpoint calculations give that
\begin{align*}
	\bb(z)&=\frac{\im}{\sqrt{2-z}}\widehat{\bY}_R(z)\begin{pmatrix}\sqrt{1-z}\\1\end{pmatrix}, \qquad 1-\epsilon<z<1,\\
	\bb(z)&=\im\sqrt{2}\sqrt[4]{1-z}\widehat{\bY}_L(z)\begin{pmatrix}1\\0\end{pmatrix}, \qquad -1<z<-1+\epsilon.
\end{align*}
Define the change of variables $s=\sqrt{1-z}$, $0<s<\sqrt{2}$. Then,
\begin{align*}
	\bb(1-s^2)&=\frac{\im}{\sqrt{1+s^2}}\widehat{\bY}_R(1-s^2)\begin{pmatrix}s\\1\end{pmatrix}, \qquad 0<s<\sqrt{\epsilon},\\
	\bb(1-s^2)&=\im\sqrt{2}\sqrt{s}\widehat{\bY}_L(1-s^2)\begin{pmatrix}1\\0\end{pmatrix}, \qquad \sqrt{2-\epsilon}<s<\sqrt{2}.
\end{align*}
These representations are analytic in neighborhoods around $0$ and $\sqrt{2}$, respectively. At any point in the interior $s_0\in(0,\sqrt{2})$, $\bJ(1-s_0^2)$ is analytic in a neighborhood of $s_0$ and invertible, so $\bU$, and therefore $\bb(1-s_0^2)$, extends analytically to this neighborhood of $s_0$. Thus, $\bb(1-\diamond^2)$ admits an analytic extension to a neighborhood of $[0,\sqrt{2}]$, meaning that it can be well-approximated on $[0,\sqrt{2}]$ with polynomials of low degree.

Denote the degree of such a polynomial by $2N+1$. Then, splitting into even and odd polynomials, $\bb$ admits an approximation of the form
\begin{equation*}
	\bb(1-s^2)\approx \bp_N(s^2)+s\bq_N(s^2),\quad s\in[0,\sqrt{2}],
\end{equation*}
where $\bp_N$ and $\bq_N$ are vectors of polynomials of degree at most $N$. Returning to $z$ and solving for $\bu_1$ gives the approximation
\begin{equation*}
	\bu_{1}(z)\approx \frac{1}{\sqrt[4]{1-z}\sqrt{z+1}}\bp_N(1-z)+\frac{\sqrt[4]{1-z}}{\sqrt{z+1}}\bq_N(1-z),\quad z\in(-1,1).
\end{equation*}
Thus, approximating the first column of $\bU$ can be posed as a problem of frame approximation rather than one of basis approximation (see~\cite[Example 3]{Frames1}). That is, we consider the frame
\begin{equation*}
	\left\{P_n^{\left(\frac{1}{4},-\frac{1}{2}\right)}w^{\left(\frac{1}{4},-\frac{1}{2}\right)}\right\}_{n=0}^\infty\cup\left\{P_n^{\left(-\frac{1}{4},-\frac{1}{2}\right)}w^{\left(-\frac{1}{4},-\frac{1}{2}\right)}\right\}_{n=0}^\infty,
\end{equation*}
where $P_n^{(\alpha,\beta)}$ denotes the $n$th Jacobi polynomial with weight function $w^{(\alpha,\beta)}(x)=(1-x)^\alpha(1+x)^\beta$. The analogous calculation for the second column of $\bU$ instead motivates the frame 
\begin{equation*}
	\left\{P_n^{\left(\frac{1}{4},\frac{1}{2}\right)}w^{\left(\frac{1}{4},\frac{1}{2}\right)}\right\}_{n=0}^\infty\cup\left\{P_n^{\left(-\frac{1}{4},\frac{1}{2}\right)}w^{\left(-\frac{1}{4},\frac{1}{2}\right)}\right\}_{n=0}^\infty.
\end{equation*} 
Because $w^{\left(\frac{1}{4},-\frac{1}{2}\right)}$ admits an expansion
\begin{equation*}
w^{\left(\frac{1}{4},-\frac{1}{2}\right)}=\sum_{n=0}^\infty c_nP_n^{\left(-\frac{1}{4},-\frac{1}{2}\right)}w^{\left(-\frac{1}{4},-\frac{1}{2}\right)},
\end{equation*}
for some coefficients $c_n$, both frames are overcomplete. Indeed, if one naively approximates
\begin{equation}\label{eq:naive_frame_approx}
\bU_{11}\approx \sum_{n=0}^{N-1} c_nP_n^{\left(-\frac{1}{4},-\frac{1}{2}\right)}w^{\left(-\frac{1}{4},-\frac{1}{2}\right)}+\sum_{n=0}^{N-1} \hat c_nP_n^{\left(\frac{1}{4},-\frac{1}{2}\right)}w^{\left(\frac{1}{4},-\frac{1}{2}\right)},
\end{equation}
for unknown coefficients $c_n$ and $\hat c_n$, the collocation matrix resulting from discretizing~\eqref{eq:sing_int_eqn} becomes increasingly ill-conditioned as $N\to\infty$.

To amend this conditioning issue, we follow the prescriptions of~\cite{Frames1,Frames2}. That is, we make the following three modifications to the construction and solution of the collocation system:
\begin{itemize}
	\item \underline{Oversample collocation points}: The singular integral equation~\eqref{eq:sing_int_eqn} is enforced at more collocation points. That is, if we include $N$ frame elements in each component of the approximate solution $\hat\bU\approx\bU$ and let $x_1,\ldots,x_M$ be the zeroes of $T_M$, the $M$th Chebyshev polynomial of the first kind, we enforce
	\begin{equation}\label{eq:approx_ls}
		\cC_{\Gamma}^+\hat\bU(x_j) - \cC_{\Gamma}^- \hat\bU(x_j) \bJ(x_j) \approx \bJ(x_j) - \bI, \quad j=1,\ldots,M,
	\end{equation}
	for some $M>N$. The approximation in~\eqref{eq:approx_ls} is made precise as an overdetermined least squares problem of the form
	\begin{equation}\label{eq:ls_prob}
		\bc=\mathrm{argmin}_{\hat\bc}\|\bA\hat\bc-\bb\|_2.
	\end{equation}
	To obtain an accurate method, $M/N$ must be sufficiently large. Our implementation defaults to $M=3N$.
	\item \underline{Truncated SVD}: The least squares problem~\eqref{eq:ls_prob} is solved via a truncated SVD which can be implemented as in Algorithm~\ref{alg:trunc_svd}. Our implementation defaults to $\epsilon=10\epsilon_{\mathrm{mach}}$ where $\epsilon_{\mathrm{mach}}$ denotes machine precision.
	\begin{algorithm}
		\caption{Truncated SVD to solve $\bc=\mathrm{argmin}_{\hat\bc}\|\bA\hat\bc-\bb\|_2$.}
		\textbf{Input: }{Matrices $\bA\in\compl^{m\times n}$, $\bb\in\compl^{m\times \ell}$ ($m\geq n$) and tolerance $\epsilon$.}\\
		Run SVD on $\bA$ to get $\bU\bSigma\bV^{*}=\bA$.\\
		Let $k$ be the number of singular values $\varsigma_1\geq\varsigma_2\geq\ldots\geq\varsigma_n$ satisfying $\varsigma_j>\epsilon\varsigma_1$, so that $1\leq k\leq n$, and let $\Tilde\bSigma=\diag(\varsigma_1,\ldots,\varsigma_k)$.\\
		Let $\Tilde\bU\in\compl^{m\times k}$ and $\Tilde\bV\in\compl^{n\times k}$ be the first $k$ columns of $\bU$ and $\bV$, respectively.\\
		Return $\bc=\Tilde\bV\Tilde\bSigma^{-1}\Tilde\bU^*\bb$.
		\label{alg:trunc_svd}
	\end{algorithm}
	\item \underline{Basis enrichment}: The frame approximation is constructed by using considerably more terms from one basis than the other. For instance, \eqref{eq:naive_frame_approx} is modified to
	\begin{equation}\label{eq:frame-approx}
		\bU_{11}\approx \sum_{n=0}^{N_2-1} c_nP_n^{\left(-\frac{1}{4},-\frac{1}{2}\right)}w^{\left(-\frac{1}{4},-\frac{1}{2}\right)}+\sum_{n=0}^{N_1-1} \hat c_nP_n^{\left(\frac{1}{4},-\frac{1}{2}\right)}w^{\left(\frac{1}{4},-\frac{1}{2}\right)},
	\end{equation}
	where $N_1+N_2=N$ and either $N_1\gg N_2$ or $N_2\gg N_1$. Our implementation defaults to $N_1=25$ and $N_2=5$. 
\end{itemize}
\begin{remark}
The collocation matrix resulting from these modifications remains ill-conditioned as $N_1\to\infty$. Despite this, results such as \cite[Theorem 5.3]{Frames1} and \cite[Theorem 1.3]{Frames2} demonstrate that frame approximations constructed in this manner are highly accurate, though we do not prove here that this accuracy persists when frame approximation is incorporated into a numerical RHP solver.
\end{remark}

\subsubsection{The local RHP for $\Tilde\bS$}
Once a numerical representation of $\bDelta$ is obtained, $\Tilde\bS$ can then be treated via the numerical method of~\cite{Olver2012,trogsworldllc} using the machinery available in the {\tt OperatorApproximation.\allowbreak jl} software package \cite{OperatorApprox}. Because the current version of {\tt OperatorApproximation.jl} requires all jump contours to be unions of line segments, we take each contour to be piecewise affine. That is, we construct the jump contours in Figure~\ref{fig:Stilde-jumps} by connecting line segments. For fixed $\xi$ in a modulated region, we shrink the local contours around $\pm\alpha_j$ at the rate $t^{-2/3}$ as $t\to\infty$ so that,  in accordance with the endpoint condition~\eqref{eq:left_endpoint}, the change in $\phi$ remains $\OO(1)$. Pursuant to~\cite[Remark 5.6.1]{trogsworldllc}, we construct the collocation system using Legendre polynomials $\left(P_n\right)_{n=0}^\infty$ rather than Chebyshev. Because Legendre polynomials have constant weight function $w(x)=1$, their Cauchy integrals are easily computed via the method of~\cite[Section 7.2]{olver_slevinsky_townsend_2020}, bypassing the need for special function evaluations. To evaluate near the contour of interest, this requires the initialization
\begin{equation*}
	C_0(z)=\cC_{[-1,1]}[P_0w](z)=\frac{1}{2\pi\im}\int_{-1}^1\frac{\df x}{x-z}=\frac{\log(z-1)-\log(z+1)}{2\pi\im}=\frac{\log(1-z)-\log(-1-z)}{2\pi\im}.
\end{equation*}
To obtain uniform accuracy at the intersection points of jump contours, one should construct the collocation system using the finite-part Cauchy integral~\cite[Definition 5.22]{trogsworldllc}. This differs from the classical Cauchy integral only at the endpoints $z=\pm1$. At these endpoints, the finite-part Cauchy integrals are generated through the forward substitution procedure using the initializations~\cite[Proposition 5.23]{trogsworldllc}
\begin{alignat*}{2}
	C_0(-1+0\ex^{\im\theta})&=\mathrm{FP}\cC_{[-1,1]}[P_0w](-1+0\ex^{\im\theta})&&=\frac{\log(2)-\im\operatorname{Arg}\left(-\ex^{\im\theta}\right)}{2\pi\im},\\
	C_0(1+0\ex^{\im\theta})&=\mathrm{FP}\cC_{[-1,1]}[P_0w](1+0\ex^{\im\theta})&&=\frac{\im\theta-\log(2)}{2\pi\im},
\end{alignat*}
where $\theta\in(-\pi,\pi]$ denotes the angle of approach.

The use of Legendre polynomials, together with the zero-sum condition~\cite[Definition 2.47]{trogsworldllc}, encodes the correct asymptotic behavior of $\tilde\bS(z)$ at all contour endpoints except $z=\pm a_j$. As $z\to a_j$, 
\begin{equation*}
	\mathbf{S}(z) = 
	\begin{cases} 
		\begin{pmatrix} \OO(1) & \OO(1)\\ \OO(1) & \OO(1) \end{pmatrix}, &\quad \text{if} \quad \mathfrak{a}_j = \frac{1}{2},\\[1.2em]
		\begin{pmatrix} \OO(|z-a_j|^{-\frac{1}{2}}) & \OO(1)\\ \OO(|z-a_j|^{-\frac{1}{2}}) & \OO(1) \end{pmatrix}, &\quad \text{if} \quad\mathfrak{a}_j = -\frac{1}{2},
	\end{cases}
\end{equation*}
and as $z\to -a_j$,
\begin{equation*}
	\mathbf{S}(z) = 
	\begin{cases} 
		\begin{pmatrix} \OO(1) & \OO(1)\\ \OO(1) & \OO(1) \end{pmatrix}, &\quad \text{if} \quad \mathfrak{a}_j = \frac{1}{2},\\[1.2em]
		\begin{pmatrix} \OO(1) & \OO(|z+a_j|^{-\frac{1}{2}})\\ \OO(1) & \OO(|z+a_j|^{-\frac{1}{2}}) \end{pmatrix}, &\quad \text{if} \quad\mathfrak{a}_j = -\frac{1}{2},
	\end{cases}
\end{equation*}
from which the behavior of $\Tilde\bS$ can be obtained since $\bDelta(z)$ is analytic in a neighborhood of $z=\pm a_j$. This behavior can be encoded with an appropriate basis or frame of shifted Jacobi polynomials and weights with parameter $0$ at one endpoint and $\pm\frac{1}{2}$ at the other.

Alternatively, this asymptotic behavior can be removed by applying a local solution in a neighborhood of $z=\pm a_j$. Then, all asymptotic conditions are encoded with the use of shifted and scaled Legendre polynomials as basis functions. It is easiest to construct a local matrix solution to $\bS$ near each endpoint before applying the transformation~\eqref{eq:outer_deform}. In a neighborhood of $z=a_j$, we seek a function satisfying
\begin{equation*}
	\bPsi_R^+(z)=\bPsi_R^-(z)\begin{pmatrix} 1 & 0 \\ \im r(z)\ex^{\phi_+(z)+\phi_-(z)} & 1\end{pmatrix},\quad z\in(a_j,c),
\end{equation*}
where $a_j<c<\alpha_j$ and $c$ is outside the neighborhood of $a_j$
where the local solution will be applied. By the Plemelj lemma, one such function is 
\begin{equation*}
	\bPsi_R(z)=\begin{pmatrix} 1 & 0 \\ \frac{1}{2\pi}\int_{a_j}^c\frac{r(s)\ex^{\phi_+(s)+\phi_-(s)}\df s}{s-z} & 1\end{pmatrix}.
\end{equation*}
To evaluate $\bPsi_R(z)$ numerically, we must compute
\begin{equation*}
	\phi_{21}(z)=\frac{1}{2\pi}\int_{a_j}^c\frac{r(s)\ex^{\phi_+(s)+\phi_-(s)}\df s}{s-z}=\im\cC_{[a_j,c]}\left[f_j\ex^{\phi_++\phi_-}(\diamond-a_j)^{\mathfrak{a}_j}(b_j-\diamond)^{\mathfrak{b}_j}\right](z),\quad z\notin[a_j,c].
\end{equation*}
Denote by $\Tilde P_n^{(\alpha,\beta)}$ the $n$th Jacobi polynomial shifted and scaled to $[a_j,c]$ with weight function $\Tilde w^{(\alpha,\beta)}(x)=(c-x)^\alpha(x-a_j)^\beta$. We approximate
\begin{equation*}
	f_j(x)\ex^{\phi_+(x)+\phi_-(x)}(b_j-x)^{\mathfrak{b}_j}=\sum_{n=0}^\infty c_n\Tilde P_n^{(0,\mathfrak{a}_j)}(x)\approx \sum_{n=0}^L c_n\Tilde P_n^{(0,\mathfrak{a}_j)}(x),\quad x\in[a_j,c],
\end{equation*}
to high precision. Then, $\phi_{21}$ is approximated by
\begin{equation*}
	\phi_{21}(z)\approx \sum_{n=0}^L \im c_n\cC_{[a_j,c]}\left[\Tilde P_n^{(0,\mathfrak{a}_j)}\Tilde w^{(0,\mathfrak{a}_j)}\right](z),
\end{equation*}
where the Cauchy integrals can be computed via the method of~\cite[Section 7.2]{olver_slevinsky_townsend_2020}, enabling the evaluation of $\phi_{21}(z)$ for a given $z$. A local solution in a neighborhood of $z=-a_j$ is given by
\begin{equation*}
	\bPsi_L(z)=\begin{pmatrix} 1 & \frac{1}{2\pi}\int_{-c}^{-a_j}\frac{r(s)\ex^{-\phi_+(s)-\phi_-(s)}\df s}{s-z} \\ 0 & 1\end{pmatrix},
\end{equation*}
which is evaluated in the same manner, mutatis mutandis.

Given local solutions $\bPsi_L,\bPsi_R$, we define $\bT(z;\xi,t)=\bT(z)$ by
\begin{equation*}
	\bT:=\begin{cases}
		\bS\bPsi_L^{-1},&\text{inside a neighborhood of }-a_j,\\
		\bS\bPsi_R^{-1},&\text{inside a neighborhood of }a_j,\\
		\bS, &\text{otherwise},
	\end{cases}
\end{equation*}
and define $\Tilde\bT(z;\xi,t)=\Tilde\bT(z)$ by 
\begin{equation}\label{eq:outer_deform_T}
	\Tilde\bT:=\begin{cases}
		\bT,&\text{inside the circles centered at }\pm\alpha_j,\\
		\bT\bDelta^{-1}, &\text{otherwise}.
	\end{cases}
\end{equation}
Then, $\Tilde{\bT}$ satisfies the jump conditions given in Figure~\ref{fig:Ttilde-jumps}.
\begin{figure}
	\centering
	\resizebox{\textwidth}{!}{%
		\begin{tikzpicture}[
			every node/.style={font=\small},
			arr/.style={postaction={decorate}, decoration={markings, mark=at position 0.55 with {\arrow{Stealth[scale=1.2]}}}},
			arr pos/.style={postaction={decorate}, decoration={markings, mark=at position #1 with {\arrow{Stealth[scale=1.2]}}}},
			dot/.style={circle, fill=black, inner sep=1pt, minimum size=3pt}
			]
			\draw[dashed, gray] (-15,0) -- (15,0);
			
			\node[dot, label=below:{$-b_j$}] at (-10,0) {};
			\node[dot, label=below:{$-\alpha_j$}] at (-7,0) {};
			\node[dot, label=below:{$-a_j$}] at (-2,0) {};
			
			\draw[arr, thick] (-5.5, 0) arc (0:90:1.5);
			\draw[arr, thick] (-7, 1.5) arc (90:180:1.5);
			\draw[arr, thick] (-8.5, 0) arc (180:270:1.5);
			\draw[arr, thick] (-7, -1.5) arc (270:360:1.5);
			
			\node[anchor=south west, inner sep=1pt] at ($(-7,0) + (30:1.6)$) {$\bDelta \bP_+^{-1} \bL^{-1} \bT_U^{-1} \bQ$};
			\node[anchor=south east, inner sep=1pt] at ($(-7,0) + (150:1.6)$) {$\bDelta \bP_+^{-1} \bT_U^{-1} \bQ$};
			\node[anchor=north east, inner sep=1pt] at ($(-7,0) + (210:1.6)$) {$\bDelta \bP_-^{-1} \bQ$};
			\node[anchor=north west, inner sep=1pt] at ($(-7,0) + (330:1.6)$) {$\bDelta \bP_-^{-1} \bL \bQ$};
			
			\draw[arr pos=0.4495, thick] (-7, 1.5) .. controls (-8, 4.5) and (-13, 4.5) .. node[pos=0.4495, above=3pt] {$\bDelta \bP^{-1} \bL^{-1} \bP \bDelta^{-1}$} (-13, 0);
			\draw[arr pos=0.5505, thick] (-13, 0) .. controls (-13, -4.5) and (-8, -4.5) .. node[pos=0.5505, below=3pt] {$\bDelta \bP^{-1} \bL \bP \bDelta^{-1}$} (-7, -1.5);
			
			\draw[arr, thick] (-5.5, 0) -- node[above=2pt] {$\bDelta \bP_-^{-1} \bJ_U \bP_+ \bDelta^{-1}$} (-2.8, 0);
			
			\draw[arr, thick] (-1.2, 0) to[out=90, in=90, looseness=1.75] (-2.8, 0);
			\draw[arr, thick] (-2.8, 0) to[out=-90, in=-90, looseness=1.75] (-1.2, 0);
			\node[anchor=south west, inner sep=1pt] at ($(-2,0) + (45:0.9)$) {$\bDelta \bPsi_L^{-1} \bDelta^{-1}$};
			
			\node[dot, label=below:{$a_j$}] at (2,0) {};
			\node[dot, label=below:{$\alpha_j$}] at (7,0) {};
			\node[dot, label=below:{$b_j$}] at (10,0) {};
			
			\draw[arr, thick] (2.8, 0) to[out=90, in=90, looseness=1.75] (1.2, 0);
			\draw[arr, thick] (1.2, 0) to[out=-90, in=-90, looseness=1.75] (2.8, 0);
			\node[anchor=north east, inner sep=1pt] at ($(2,0) + (225:0.9)$) {$\bDelta \bPsi_R^{-1} \bDelta^{-1}$};
			
			\draw[arr, thick] (2.8, 0) -- node[above=2pt] {$\bDelta \bP_-^{-1} \bJ_L \bP_+ \bDelta^{-1}$} (5.5, 0);
			
			\draw[arr, thick] (8.5, 0) arc (0:90:1.5);
			\draw[arr, thick] (7, 1.5) arc (90:180:1.5);
			\draw[arr, thick] (5.5, 0) arc (180:270:1.5);
			\draw[arr, thick] (7, -1.5) arc (270:360:1.5);
			
			\node[anchor=south west, inner sep=1pt] at ($(7,0) + (30:1.6)$) {$\bDelta \bP_+^{-1} \bT_L^{-1} \bQ$};
			\node[anchor=south east, inner sep=1pt] at ($(7,0) + (150:1.6)$) {$\bDelta \bP_+^{-1} \bU^{-1} \bT_L^{-1} \bQ$};
			\node[anchor=north east, inner sep=1pt] at ($(7,0) + (210:1.6)$) {$\bDelta \bP_-^{-1} \bU \bQ$};
			\node[anchor=north west, inner sep=1pt] at ($(7,0) + (330:1.6)$) {$\bDelta \bP_-^{-1} \bQ$};
			
			\draw[arr pos=0.5505, thick] (13, 0) .. controls (13, 4.5) and (8, 4.5) .. node[pos=0.5505, above=3pt] {$\bDelta \bP^{-1} \bU^{-1} \bP \bDelta^{-1}$} (7, 1.5);
			\draw[arr pos=0.4495, thick] (7, -1.5) .. controls (8, -4.5) and (13, -4.5) .. node[pos=0.4495, below=3pt] {$\bDelta \bP^{-1} \bU \bP \bDelta^{-1}$} (13, 0);
			
		\end{tikzpicture}
	}
	\caption{Jump contours and matrices associated with $\Tilde\bT(z;\xi,t)$.}
	\label{fig:Ttilde-jumps}
\end{figure}
Accordingly, $\Tilde{\bT}$ can be solved for numerically using bases of Legendre polynomials as described above. The soliton gas solution $u(x,t)$ of \eqref{eq:mKdV} is then recovered from ${\bT}(z)= {\bT}(z;x,t)$ via the formula
\begin{equation*}
	u(x,t) = \lim_{z\to\infty} -2 z \bT_{12}(z;x,t).
\end{equation*}
\subsection{Soliton addition}
Multiple solitons can be inserted into soliton gases via the method of \cite[Section 3]{EffSG}. Additional solitons can be inserted into an mKdV soliton gas by supplementing \rhref{rhp:mKdV} with appropriate residue conditions. That is, to insert $n$ solitons with spectral parameters $\kappa_1,\ldots,\kappa_n\in\real_+\setminus\{0\}$ and norming constants $\chi_1,\ldots,\chi_n\in\real\setminus\{0\}$, we consider solving the following RHP:
\begin{rhp}[mKdV soliton gas with solitons]
	Let $(x,t)\in\mathbb{R}\times\mathbb{R}_{+}$ be fixed. Find a $2\times 2$ matrix-valued function $\mathbf{N}(\lambda)= \mathbf{N}(\lambda;x,t)$ with the following properties:
	\begin{itemize}
		\item[]\textbf{Analyticity:} $\mathbf{N}(\lambda)$ is analytic for $\lambda\in\mathbb{C}\setminus\mathrm{cl}( \im\Sigma_+ \cup \im \Sigma_-)$, admitting continuous boundary values on $\im\Sigma_+ \cup \im \Sigma_-$, with the exception of simple poles at $\lambda=\pm\im \kappa_k$, $\kappa_k>0$, $k=1,2,\ldots,n$, in the complement of the collection of intervals $\mathrm{cl}( \im\Sigma_+ \cup \im \Sigma_-)$.
		\item[]\textbf{Jump conditions:} The boundary values $\mathbf{N}^+(\lambda)$ (resp.\@ $\mathbf{N}^-(\lambda)$) from the left (resp.\@ right) are related via
		\begin{align*}
			\mathbf{N}^+(\lambda)&=\mathbf{N}^-(\lambda)\begin{pmatrix} 1 & 0 \\ 2\im r_1(\lambda)\ex^{2\im(x \lambda + 4 t \lambda^3)} & 1\end{pmatrix},\quad \lambda\in \im(a_k,b_k),\\
			\mathbf{N}^+(\lambda)&=\mathbf{N}^-(\lambda)\begin{pmatrix} 1 &  2\im r_1(\lambda)\ex^{-2\im(x\lambda + 4 t \lambda^3)} \\ 0 & 1\end{pmatrix},\quad \lambda\in \im(-b_k,-a_k), \quad k=1,\ldots,G.
		\end{align*}
		\item[]\textbf{Residue conditions:} At each simple pole $\lambda=\pm\im\kappa_k$, $k=1,2,\ldots,n$, $\mathbf{N}(\lambda)$ satisfies
		\begin{align*}
			\Res_{\lambda=\im \kappa_k} \mathbf{N}(\lambda) &= \lim_{\lambda\to\im\kappa_k} \mathbf{N}(\lambda) \begin{pmatrix} 0 & 0 \\ -\im \chi_k \ex^{2\im (\im \kappa_k x - 4\im\kappa_k^3 t)} & 0 \end{pmatrix},\\
			\Res_{\lambda=-\im \kappa_k} \mathbf{N}(\lambda) &= \lim_{\lambda\to-\im\kappa_k} \mathbf{N}(\lambda) \begin{pmatrix} 0 & -\im \chi_k \ex^{2\im (\im \kappa_k x - 4\im\kappa_k^3 t)}\\ 0 & 0 \end{pmatrix},
		\end{align*}
		with norming constants $\chi_k\in\mathbb{R}\setminus\{0\}$.
		\item[]\textbf{Normalization:} $\mathbf{N}(\lambda)=\bI + \mathrm{O}(\lambda^{-1})$ as $\lambda\to\infty$.
	\end{itemize}
	\label{rhp:mKdV-soliton}
\end{rhp}
Just as in the case of \rhref{rhp:mKdV}, \rhref{rhp:mKdV-soliton} is necessarily augmented with the endpoint conditions, given by the latter condition in \eqref{basic-endpoint}.
The residue conditions are included in the second stage of our numerical method (solving for $\Tilde\bT$), with deformations applied as described in \cite[Section 3]{EffSG}. In particular, we apply the pole-flipping transformation
\begin{equation}\label{eq:pole-flip}
	\hat{\bY}(z)=\bY(z)v(z)^{\sigma_3},\quad v(z)=\prod_{k\in K}\frac{z-\kappa_k}{z+\kappa_k},
\end{equation}
where for some constant $c>0$, $K$ is an index set corresponding to ``large'' residue conditions:
\begin{equation}\label{eq:flip-tol}
	K=\left\{k:\left|\chi_k\ex^{\phi_+(\kappa_k)+\phi_-(\kappa_k)}\right|>c\right\}.
\end{equation}
Our implementation takes $c=10^4$ as the default value.
\begin{remark}
	Applying the pole-flipping transformation~\eqref{eq:pole-flip} may introduce conditioning issues into the collocation system. When applying the steepest descent deformations to $\hat\bY$, $\frac{1}{v^2}$ appears in the jump conditions, and this function can become large on the jump contours\footnote{For instance, this can be on the order of $10^7$ in Example~\ref{ex:5g5}.}. This is partially mitigated by choosing a large value for $c$ in~\eqref{eq:flip-tol} but comes at the expense of conditioning issues introduced by large residue conditions.
	
	Empirically, we find that when the collocation system $\bA\bc=\bb$ is ill-conditioned, row- and column-scaled left and right diagonal preconditioners improve the accuracy of the computed solution. That is, we define a diagonal left preconditioner by
	\begin{equation*}
		(\bD_L)_{jj} = \max_k |\bA_{jk}|,
	\end{equation*}
	and a diagonal right preconditioner by
	\begin{equation*}
		(\bD_R)_{jj} = \max_k \left|\left(\bD_L^{-1} \bA\right)_{kj}\right|,
	\end{equation*}
	and solve the equivalent system
	\begin{equation*}
		\bD_L^{-1} \bA \bD_R^{-1} \mathbf{y} = \bD_L^{-1} \mathbf{b}.
	\end{equation*}
\end{remark}
\begin{figure}
		\centering
		\includegraphics[width=\linewidth]{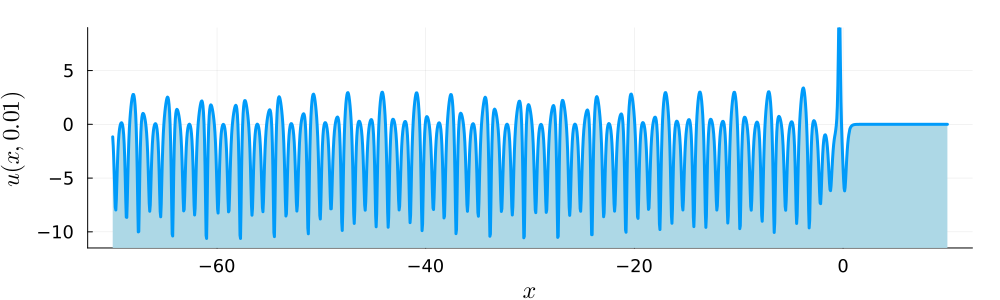}\\
		\includegraphics[width=\linewidth]{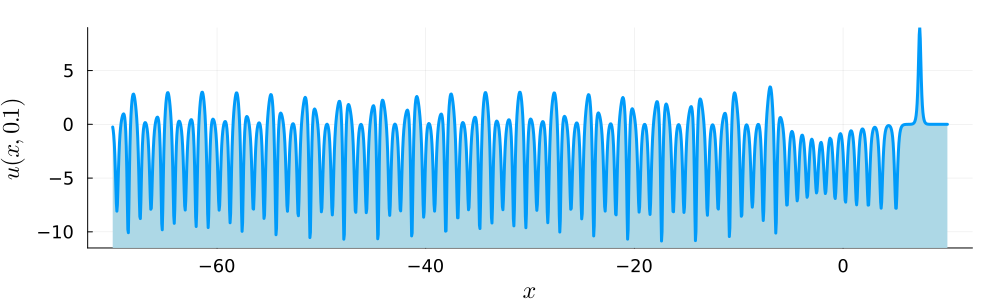}\\
		\includegraphics[width=\linewidth]{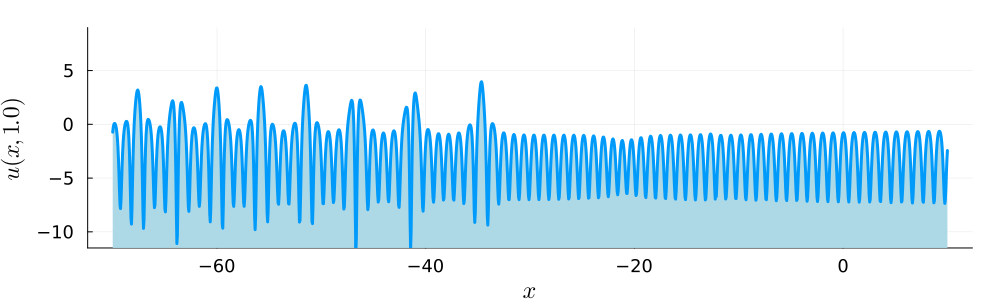}
		\caption{mKdV hybrid soliton and anti-soliton gas with $r_1(\lambda)$ supported on two pairs of bands carrying opposite signs, nonlinearly superimposed with a soliton and an anti-soliton.}
		\label{fig:mkdv-sol-v-anti}
	\end{figure}

\section{Modifications for the KdV equation}\label{sect:kdv}
Now, consider the KdV equation~\eqref{eq:KdV}.
Define
\begin{equation*}
	\bJ_L(z;\xi,t)=\begin{pmatrix} 1 & 0 \\ -\im r(z)\ex^{-8t\theta(z;\xi)} & 1\end{pmatrix},\quad \bJ_U(z;\xi,t)=\begin{pmatrix} 1 &  \im r(z)\ex^{8t\theta(z;\xi)} \\ 0 & 1\end{pmatrix}.
\end{equation*}
To solve~\rhref{rhp:KdV} in the rotated $z=-\im\lambda$ plane, we seek a vector-valued function $\bY(z;\xi,t)=\bY(z)$ satisfying
\begin{alignat*}{2}
	\mathbf{Y}^+(z)&=\mathbf{Y}^-(z) \bJ_L(z;\xi,t),&&\quad z\in \Sigma_+,\qquad \theta(z;\xi):= \xi z - z^3,\\
	\mathbf{Y}^+(z)&=\mathbf{Y}^-(z)\bJ_U(z;\xi,t),&&\quad z\in \Sigma_-,\\
	\mathbf{Y}(z)&=\begin{pmatrix}
		1&1
	\end{pmatrix}+\OO\left(z^{-1}\right),&&\quad z\to\infty,
\end{alignat*}
that is analytic elsewhere. We do not explicitly enforce the symmetry condition $\bY(-z)=\bY(z)\sigma_1$ in our numerical method. 
We similarly define
\begin{equation*}
	\begin{alignedat}{2}
		\mathbf{T}_L(z;\xi,t) &= \begin{pmatrix} 0 &-\frac{\im}{ r(z)}\mathrm{e}^{8t\theta(z;\xi)}\\ -\mathrm{i} r(z)\mathrm{e}^{-8t\theta(z;\xi)} & 0\end{pmatrix}, 
		&\quad \mathbf{L}(z;\xi,t) &= \begin{pmatrix} 1 & 0 \\ -\frac{\mathrm{i}}{r(z)}\mathrm{e}^{-8t\theta(z;\xi)} & 1 \end{pmatrix},\\
		\mathbf{T}_U(z;\xi,t) &= \begin{pmatrix} 0 &\im r(z)\mathrm{e}^{8t\theta(z;\xi)}\\ \frac{\im}{ r(z)}\mathrm{e}^{-8t\theta(z;\xi)} & 0\end{pmatrix}, 
		&\quad \mathbf{U}(z;\xi,t) &= \begin{pmatrix} 1 & \frac{\mathrm{i}}{r(z)}\mathrm{e}^{8t\theta(z;\xi)} \\ 0 & 1 \end{pmatrix}.
	\end{alignedat}
\end{equation*}
With these definitions, we perform the same sequence of steepest descent deformations as before. Then, $\bS$ is $1\times2$ row-vector-valued and satisfies the jump conditions given in Figure~\ref{fig:all-jumps2}. On the appropriate contours,
\begin{equation*}
	\begin{alignedat}{2}
		\bP^{-1}_-\bT_L\bP_+&=\begin{pmatrix} 0 &-\frac{\im}{ \ex^{A_k(\xi,t)}r}\\ -\im\ex^{A_k(\xi,t)} r & 0\end{pmatrix},&\quad
		\bP^{-1}\bU\bP&=\begin{pmatrix} 1 & \frac{\mathrm{i}}{r}\mathrm{e}^{-2\phi} \\ 0 & 1 \end{pmatrix},\\
		\bP^{-1}_-\bJ_L\bP_+&=\begin{pmatrix} 1 & 0 \\ -\im r\ex^{\phi_++\phi_-} & 1\end{pmatrix},&\quad
		\bP^{-1}_+\bT_L^{-1}\bQ&=\begin{pmatrix} 0 &\frac{\im}{r}\ex^{-\phi_+}\\ \im r\ex^{\phi_+} & 0\end{pmatrix},\\
		\bP^{-1}_+\bU^{-1}\bT_L^{-1}\bQ&=\begin{pmatrix} \ex^{-\phi_+} &\frac{\im}{r}\ex^{-\phi_+}\\ \im r\ex^{\phi_+} & 0\end{pmatrix},&\quad
		\bP^{-1}_-\bU\bQ&=\begin{pmatrix} \ex^{-\phi_-} &\frac{\im}{r}\ex^{-\phi_-}\\ 0 & \ex^{\phi_-}\end{pmatrix}.
	\end{alignedat}
\end{equation*}
To solve this problem numerically, we again solve for a $2\times2$ matrix-valued function $\bDelta(z;\xi,t)=\bDelta(z)$ with jump conditions pictured in Figure~\ref{fig:delta-jumps}. However, in contrast with the mKdV problem, such a $\bDelta$ may fail to exist at a set of points $(x,t)$, isolated in $t$ for fixed $x$ and isolated in $x$ for fixed $t$~\cite[Theorem 3.3]{prod-recov}. Due to this isolated nature, prior numerical work has not needed to account for this behavior~\cite{EffSG,BilmanT17,TrogdonOD12}, but we observe that numerical errors resulting from it compound within our two-stage procedure, leading to notable accuracy loss near these points $(x,t)$. One remedy is to directly solve for $\bT$ rather than using a two-stage procedure. While this approach avoids compounding errors, the nonexistence of a bounded matrix solution still impacts numerical accuracy near the relevant points $(x,t)$. Empirically, such a one-stage method is also less robust at handling long-time evolution. Instead, we implement a modified two-stage solution procedure.

Rather than attempt to construct a bounded solution that may not exist, we introduce a simple pole at the origin to the construction of $\bDelta$. In particular, we require $\bDelta$ to additionally satisfy the residue condition
\begin{equation}\label{eq:kdv-res}
	\Res_{z=0}\bDelta(z)=\lim_{z\to0}\bDelta(z)\bB,\qquad \bB:=\im\begin{pmatrix}1&1\\-1&-1\end{pmatrix}.
\end{equation}
\begin{remark}
    We say that a point $(x,t)$ is generic if a bounded matrix solution exists at that point. At a generic point, this construction ensures that $\bDelta$ has determinant 1, satisfies the appropriate symmetry $\bDelta(-z)=\sigma_1\bDelta(z)\sigma_1$, and has a pole at the origin of the form
    \begin{equation*}
    	\bDelta(z)=\frac{a_{-1}}{z}\begin{pmatrix}1&1\\-1&-1\end{pmatrix}+\OO(1),\quad a_{-1}\in\compl,
    \end{equation*}
    as $z\to0$. At nongeneric points, these properties can be validated empirically, and we proceed with the same construction.
    This construction is only necessary for $(x,t)$ near nongeneric points, but since a pole can be inserted at generic points as well, we apply it for all $(x,t)$ to obtain a single numerical method for both cases.
\end{remark}
To impose this numerically, we return to the toy problem of Section~\ref{sect:frames} and augment the ansatz~\eqref{eq:ansatz} with an unknown matrix $\bDelta_{-1}\in\compl^{2\times2}$:
\begin{equation*}
	\bDelta(z)=\bI+\mathcal C_{\Gamma}\bU(z)+z^{-1}\bDelta_{-1},
\end{equation*}
which yields the singular integral equation
\begin{equation*}
	\cC_{\Gamma}^+\bU(z)-\cC_{\Gamma}^-\bU(z)\bJ(z)+z^{-1}\bDelta_{-1}(\bI-\bJ(z))=\bJ(z)-\bI,\quad z\in\Gamma,
\end{equation*}
together with the residue condition
\begin{equation*}
	\bDelta_{-1}=\bigl(\bI+\mathcal C_{\Gamma}\bU(0)\bigr)\bB.
\end{equation*}
In practice, this entails augmenting each block of the collocation system with an extra row and column.

Once a numerical representation of $\bDelta$ is obtained, $\Tilde\bT$ as defined in~\eqref{eq:outer_deform_T} again satisfies the jump conditions given in Figure~\ref{fig:Ttilde-jumps}. Although $\bDelta$ has a pole at the origin, $\Tilde\bT$ does not. Because $\det(\bDelta)=1$,
\begin{equation*}
	\bDelta(z)=-\frac{\im a_{-1}}{z}\bB+\OO(1),\quad \bDelta(z)^{-1}=\frac{\im a_{-1}}{z}\bB+\OO(1),\quad z\to0.
\end{equation*}
The symmetry $\bT(-z)=\bT(z)\sigma_1$ implies that $\bT(0)=t_0\begin{pmatrix}1&1\end{pmatrix}$ for some $t_0\in\compl$. Therefore,
\begin{equation*}
	\Res_{z=0}\Tilde\bT(z)=\Res_{z=0}\bT(z)\bDelta(z)^{-1}=\im a_{-1}t_0\begin{pmatrix}1&1\end{pmatrix}\bB=\begin{pmatrix}0&0\end{pmatrix}.
\end{equation*}
Conversely, if $\Tilde\bT$ is regular at the origin and satisfies $\Tilde\bT(-z)=\Tilde\bT(z)\sigma_1$, then $\Tilde\bT(0)=\Tilde t_0\begin{pmatrix}1&1\end{pmatrix}$ for some $\Tilde t_0\in\compl$, and
\begin{equation*}
	\Res_{z=0}\bT(z)=\Res_{z=0}\Tilde\bT(z)\bDelta(z)=-\im a_{-1}\Tilde t_0\begin{pmatrix}1&1\end{pmatrix}\bB=\begin{pmatrix}0&0\end{pmatrix}.
\end{equation*}
Thus, no residue condition need be imposed, and it suffices to find some $\Tilde\bT$ that is regular at the origin and satisfies the symmetry condition $\Tilde\bT(-z)=\Tilde\bT(z)\sigma_1$. This means that once a numerical representation of $\bDelta$ is obtained, $\Tilde\bT$ is computed in the same manner as for the mKdV equation, modulo computing a vector, rather than matrix, solution and the necessary sign changes in the jump conditions. The soliton gas solution $u(x,t)$ of \eqref{eq:KdV} is then recovered from ${\bT}(z)={\bT}(z;x,t)$ via the formula
\begin{equation*}
	u(x,t) = \lim_{z\to\infty} 2 z^2 (\bT_1(z;x,t)\bT_2(z;x,t) - 1).
\end{equation*}

\subsection{Soliton addition}
Multi-soliton solutions are again superimposed onto
 KdV soliton gases via the method of \cite[Section 3]{EffSG} by supplementing \rhref{rhp:KdV} with appropriate residue conditions. To insert $n$ solitons with spectral parameters $\kappa_1,\ldots,\kappa_n\in\real_+\setminus\{0\}$ and norming constants $\chi_1,\ldots,\chi_n\in\real_+\setminus\{0\}$, we consider solving the following RHP:
\begin{rhp}[KdV soliton gas with solitons]
	Let $(x,t)\in\mathbb{R}\times\mathbb{R}_{+}$ be fixed. Find a $1\times 2$ row-vector-valued function $\mathbf{N}(\lambda)= \mathbf{N}(\lambda;x,t)$ with the following properties:
	\begin{itemize}
		\item[]\textbf{Analyticity:} $\mathbf{N}(\lambda)$ is analytic for $\lambda\in\mathbb{C}\setminus\mathrm{cl}( \im\Sigma_+ \cup \im \Sigma_-)$, admitting continuous boundary values on $\im\Sigma_+ \cup \im \Sigma_-$, with the exception of simple poles at $\lambda=\pm\im \kappa_k$, $\kappa_k>0$, $k=1,2,\ldots,n$, in the complement of the collection of intervals $\mathrm{cl}( \im\Sigma_+ \cup \im \Sigma_-)$.
		\item[]\textbf{Jump conditions:} The boundary values $\mathbf{N}^+(\lambda)$ (resp.\@ $\mathbf{N}^-(\lambda)$) from the left (resp.\@ right) are related via
		\begin{align*}
			\mathbf{N}^+(\lambda)&=\mathbf{N}^-(\lambda)\begin{pmatrix} 1 & 0 \\ -2\im r_1(\lambda)\ex^{2\im(x \lambda + 4 t \lambda^3)} & 1\end{pmatrix},\quad \lambda\in \im(a_k,b_k),\\
			\mathbf{N}^+(\lambda)&=\mathbf{N}^-(\lambda)\begin{pmatrix} 1 &  2\im r_1(\lambda)\ex^{-2\im(x\lambda + 4 t \lambda^3)} \\ 0 & 1\end{pmatrix},\quad \lambda\in \im(-b_k,-a_k), \quad k=1,\ldots,G.
		\end{align*}
		\item[]\textbf{Residue conditions:} At each simple pole $\lambda=\pm\im\kappa_k$, $k=1,2,\ldots,n$, $\mathbf{N}(\lambda)$ satisfies
		\begin{align*}
			\Res_{\lambda=\im \kappa_k} \mathbf{N}(\lambda) &= \lim_{\lambda\to\im\kappa_k} \mathbf{N}(\lambda) \begin{pmatrix} 0 & 0 \\ \im \chi_k \ex^{2\im (\im \kappa_k x - 4\im\kappa_k^3 t)} & 0 \end{pmatrix},\\
			\Res_{\lambda=-\im \kappa_k} \mathbf{N}(\lambda) &= \lim_{\lambda\to-\im\kappa_k} \mathbf{N}(\lambda) \begin{pmatrix} 0 & -\im \chi_k \ex^{2\im (\im \kappa_k x - 4\im\kappa_k^3 t)}\\ 0 & 0 \end{pmatrix},
		\end{align*}
		with norming constants $\chi_k\in\mathbb{R}_+\setminus\{0\}$.
		\item[]\textbf{Normalization:} $\mathbf{N}(\lambda)=\begin{pmatrix} 1 & 1\end{pmatrix} + \mathrm{O}(\lambda^{-1})$ as $\lambda\to\infty$.
		\item[]\textbf{Symmetry condition:} $\mathbf{N}(-\lambda)=\mathbf{N}(\lambda)\sigma_1$.
	\end{itemize}
	\label{rhp:KdV-soliton}
\end{rhp}
We again augment \rhref{rhp:KdV-soliton} by the endpoint conditions given by the first condition in \eqref{basic-endpoint}.
The residue conditions are again included in the second stage of our numerical method (solving for $\Tilde\bT$), with pole-flipping transformations and deformations as described in \cite[Section 3]{EffSG} applied in the same manner as for mKdV.
\begin{figure}
	\includegraphics[width=\linewidth]{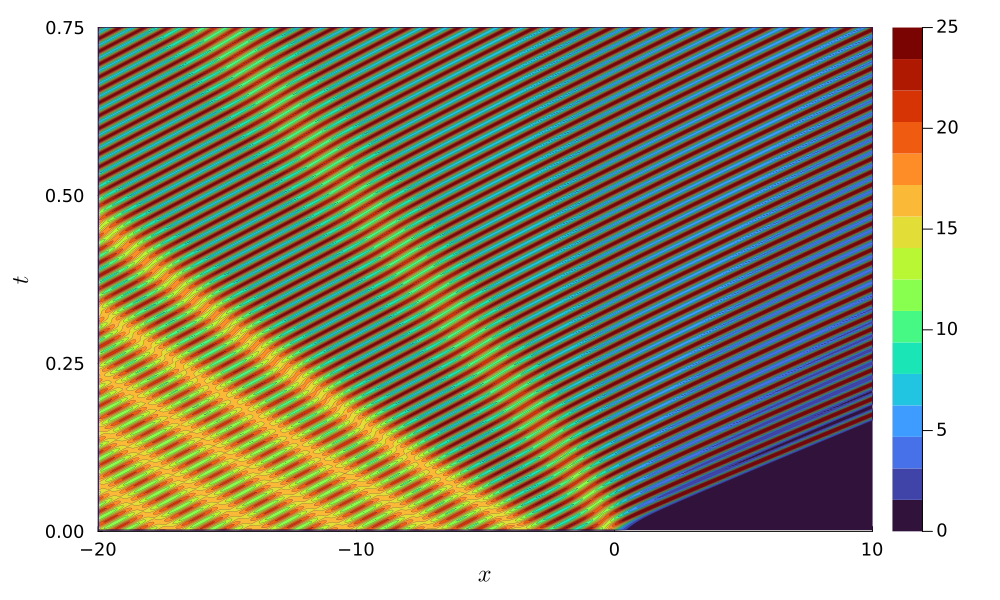}
	\caption{Density plot of a KdV soliton gas with $r_1(\lambda)$ supported on two pairs of bands with an additional soliton in between.}
	\label{fig:g2-wedge}
\end{figure}

\section{Examples and demonstration of convergence}
\subsection{Convergence}
\begin{figure}
	\includegraphics[width=\linewidth]{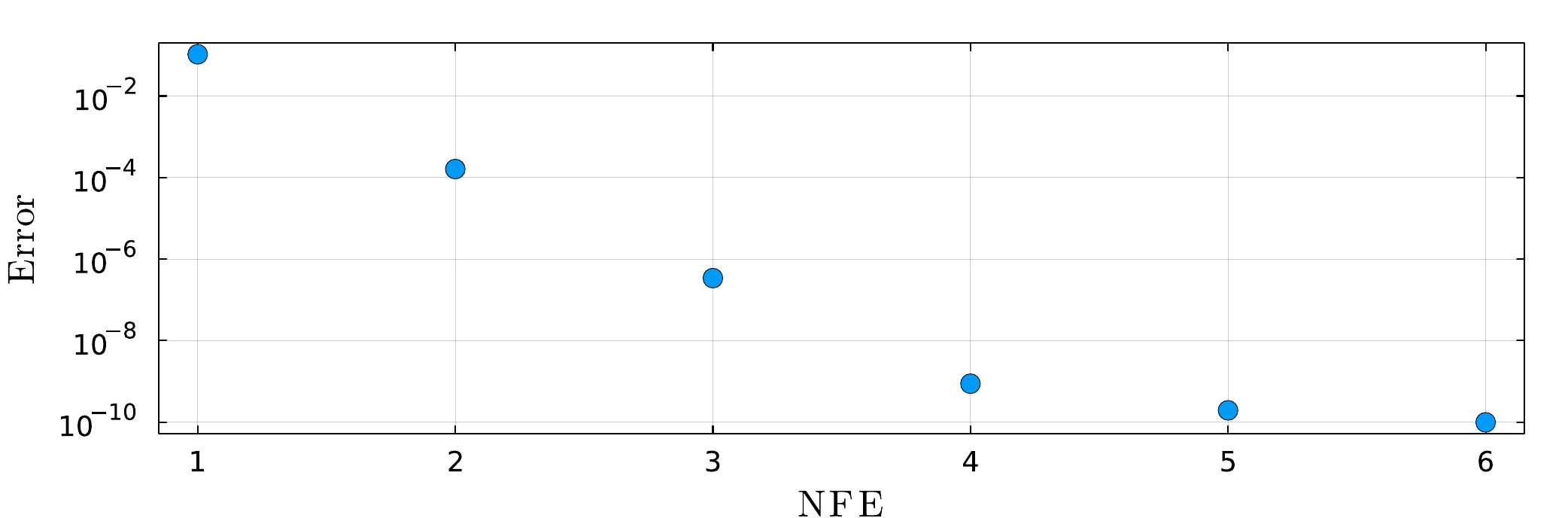}
	\caption{Maximum pointwise errors in the computation of $\bDelta(z)$ on the circle $|z|=0.01$ for a varying number of frame elements (NFE). In the notation of~\eqref{eq:frame-approx}, $N_2=\mathrm{NFE}$ and $N_1=4\mathrm{NFE}$. 16 NFE is used as the reference solution in comparisons.}
	\label{fig:Delta-errs}
\end{figure}
In Figure~\ref{fig:Delta-errs}, we demonstrate the convergence of our numerical method for computing $\bDelta$ in the context of the KdV equation, near a point $(x,t)$ where a bounded matrix solution appears not to exist. We plot the absolute pointwise error made in computing $\bDelta$ on a small circle around the origin:
\begin{equation*}
	\max_{\theta\in[-\pi,\pi]}\left\|\bDelta_p(0.01\ex^{\im\theta})-\bDelta_{\mathrm{ref}}(0.01\ex^{\im\theta})\right\|_2,
\end{equation*}
where $p$ denotes a measure of the number of frame elements used, denoted by ``NFE'' in Figure~\ref{fig:Delta-errs}, and $\bDelta_{\mathrm{ref}}$ denotes the reference solution computed with a large value of $p$. Here, $r_1(\mathrm{i}z)$ is supported on one pair of bands (in the notation of~\eqref{eq:r1-practice}) $I_1=(1.5,2.5)$ with $f_1(z)=1$ and $\mathfrak a_1=\mathfrak b_1=\frac{1}{2}$, and we consider the point $x=-0.4376211$, $t=0.1$. We observe that the addition of the residue condition~\eqref{eq:kdv-res} appears to yield a convergent numerical method for computing~$\bDelta$.

To verify numerically that the computed functions solve~\eqref{eq:KdV} and~\eqref{eq:mKdV}, we evaluate the residual
\begin{equation*}
	R(x,t) = u_t + 6u^{\eta}u_x + u_{xxx},\qquad \eta=1 \text{ (KdV)},\quad \eta=2 \text{ (mKdV)},
\end{equation*}
of the numerical solution, where the derivatives are computed via the trapezoid rule applied to the Cauchy integral formula~\cite{trefethenweideman2014, gautschi2012}. This entails evaluating $u(x,t)$ at nearby complex values of $x$ and $t$, using the same numerical method with $\alpha_j=\alpha_j(\re\xi)$, while retaining the complex values of $x$ and $t$ in the phase and jump matrices.

We take $r_1(\mathrm{i}z)$ supported on $I_1=(1.5,2.5)$ with $f_1(z)=2$ and $\mathfrak a_1=\mathfrak b_1=\frac{1}{2}$ and evaluate the residual in the bulk of the modulated region at $x_0=4t\xi_0$ for various $t$, where $\xi_0=(\xi_{1,1}+\xi_{1,2})/2\approx 1.0143189873$. The Cauchy integrals are evaluated using $M=128$ quadrature points on circles of radii $(r_x,r_t)=(0.43,0.02)$ for KdV and $(0.25,0.012)$ for mKdV. Table~\ref{tab:residual} reports the absolute residual $|R(x_0,t)|$ and the relative residual $|R|/(|u_t|+|6u^{\eta}u_x|+|u_{xxx}|)$. We observe that our method is highly accurate. As $t\to\infty$, we expect some precision loss since the computation of $\mathfrak h$ scales each $\Omega_\ell(\xi)$ by $t$ (before reducing it modulo $2\pi$),
and the local deformations shrink towards a singularity; however, even at $t=10^6$, our method remains quite accurate.
\begin{table}
	\centering
	\begin{tabular}{c|cc|cc}
		& \multicolumn{2}{c|}{KdV} & \multicolumn{2}{c}{mKdV}\\
		$t$ & absolute & relative & absolute & relative\\
		\hline
        \noalign{\vskip 2pt}
		$10^{-1}$ & $3.4\times10^{-12}$ & $4.9\times10^{-14}$ & $9.4\times10^{-12}$ & $7.7\times10^{-13}$ \\
		$1$ & $7.9\times10^{-11}$ & $6.6\times10^{-14}$ & $1.4\times10^{-11}$ & $4.7\times10^{-14}$ \\
		$10$ & $2.5\times10^{-10}$ & $7.1\times10^{-13}$ & $2.0\times10^{-10}$ & $3.3\times10^{-13}$ \\
		$10^{2}$ & $1.1\times10^{-9}$ & $5.6\times10^{-12}$ & $5.5\times10^{-11}$ & $1.6\times10^{-13}$ \\
		$10^{3}$ & $3.5\times10^{-10}$ & $3.6\times10^{-13}$ & $4.2\times10^{-10}$ & $1.6\times10^{-12}$ \\
		$10^{6}$ & $3.4\times10^{-6}$ & $3.0\times10^{-9}$ & $1.7\times10^{-6}$ & $6.1\times10^{-9}$ \\
	\end{tabular}
	\caption{Residual $R=u_t+6u^{\eta}u_x+u_{xxx}$ of the computed KdV ($\eta=1$) and mKdV ($\eta=2$) soliton gases at $x_0=4t\xi_0$, $\xi_0\approx 1.0143189873$ with derivatives via the Cauchy integral formula. Here, $|R|$ is deemed the absolute residual, and $|R|/(|u_t|+|6u^{\eta}u_x|+|u_{xxx}|)$ is the relative residual.}
	\label{tab:residual}
\end{table}

\subsection{Examples}
In this subsection, we enumerate the examples found throughout this paper. All parameters are given in the notation of~\eqref{eq:r1-practice}.
\subsubsection{3 pairs of bands with 2 solitons}\label{ex:mkdv-g3} In Figure~\ref{fig:mkdv-g3-intro}, we plot an mKdV soliton gas corresponding to $r_1(\mathrm{i}z)$ supported on three pairs of bands, nonlinearly superimposed with two solitons. Here, $I_1=(1,1.3)$, $I_2=(1.8,2.1)$, $I_3=(2.6,2.9)$, with $f_1(z)=f_2(z)=f_3(z)=2$ and $\mathfrak a_k=\mathfrak b_k=\frac{1}{2}$ for $k=1,2,3$. The solitons are associated with (see \rhref{rhp:mKdV-soliton}) $\kappa_1=3.05$, $\kappa_2=3.3$ with the norming constants $\chi_1=\chi_2=1$.
\subsubsection{5 pairs of bands with 5 solitons}\label{ex:5g5} In Figure~\ref{fig:soliton-gas-wide-1}, we plot a KdV soliton gas corresponding to $r_1(\mathrm{i}z)$ supported on five pairs of bands, nonlinearly superimposed with five solitons. Here, $I_1 = (0.25,0.5)$, $I_2 = (0.8,1.2)$, $I_3=(1.5,2)$, $I_4=(2.5,3)$, $I_5=(4,5)$, with $f_1(z)=2$, $f_2(z)=1$, $f_3(z)=1/2$, $f_4(z)=1/4$, $f_5(z)=1/8$ and $\mathfrak a_k=\mathfrak b_k=\frac{1}{2}$ for $k=1,\ldots,5$. The solitons are associated with (see \rhref{rhp:KdV-soliton}) $\kappa_1=0.1$, $\kappa_2 = 0.7$, $\kappa_3=2.25$, $\kappa_4=3.5$, $\kappa_5 = 5.5$ with the norming constants $\chi_1=10^5$, $\chi_2=1000$, $\chi_3=100$, $\chi_4=10$, and $\chi_5=10^{-6}$.
\subsubsection{1 pair of bands with 2 solitons} In Figure~\ref{fig:wedge}, we consider a KdV soliton gas corresponding to $r_1(\mathrm{i}z)$ supported on one pair of bands, nonlinearly superimposed with two solitons. Here, $I_1=(1.5,2.5)$, $f_1(z)=2$, and $\mathfrak a_1=\mathfrak b_1=\frac{1}{2}$. The solitons are associated with the eigenvalue parameters $\kappa_1=1$, $\kappa_2=4$ and the norming constants $\chi_1=10$, $\chi_2=10^{-10}$. 
\subsubsection{2 pairs of bands with 1 soliton} In Figure~\ref{fig:g2-wedge}, we consider a KdV soliton gas corresponding to $r_1(\mathrm{i}z)$ supported on two pairs of bands, nonlinearly superimposed with one soliton. Here, $I_1=(1.5,2.5)$, $I_2=(3,4)$, $f_1(z)=f_2(z)=2$, and $\mathfrak a_1=\mathfrak b_1=\mathfrak a_2=\mathfrak b_2=\frac{1}{2}$. The soliton is associated with the eigenvalue parameter $\kappa_1=2.75$ and the norming constant $\chi_1=1$. 
\subsubsection{2 pairs of bands with opposite signs with 1 soliton and 1 anti-soliton} In Figure~\ref{fig:mkdv-sol-v-anti}, we consider an mKdV hybrid soliton and anti-soliton gas corresponding to $r_1(\mathrm{i}z)$ supported on two pairs of bands, nonlinearly superimposed with a soliton and an anti-soliton. Here, $I_1=(1.5,2.5)$, $I_2=(3,4)$, $f_1(z)=1$, $f_2(z)=-1$, and $\mathfrak a_1=\mathfrak a_2=\frac{1}{2}$, $\mathfrak b_1=\mathfrak b_2=-\frac{1}{2}$. The soliton is associated with the eigenvalue parameter $\kappa_1=4.5$ and the norming constant $\chi_1=10^{-2}$, while the anti-soliton is associated with the eigenvalue parameter $\kappa_2=2.75$ and the norming constant $\chi_2=-1$.

\section*{Acknowledgments}
We thank Bob Jenkins and Ken McLaughlin for helpful discussions. This work was supported by the National Science Foundation under Grant No.\@ DMS-2510003 (DB) and Grant No.\@ DMS-2306438 (TT). Any opinions, findings, and conclusions or recommendations expressed in this material are those of the authors and do not necessarily reflect the views of the National Science Foundation. Parts of
this work were completed on Hyak, UW's high-performance computing cluster.

\appendix
	\section{Computing the modulation parameter and regions}\label{sect:alpha}
To determine the bounds $\xi_{j,1},\xi_{j,2}$ of the $j$th modulated region and the value of the modulation parameter $\alpha_j(\xi)$ for $\xi\in\left[\xi_{j,1},\xi_{j,2}\right]$, we construct functions $F_j(\xi,\alpha)$ with zeroes corresponding to critical values. Consider the following scalar RHP:
\begin{rhp}\label{rhp:gmod}
	Find a function $\check{\mathfrak{g}}$ with the following properties:
	\begin{itemize}
		\item[]\textbf{Analyticity:} $\check{\mathfrak{g}}(\zeta)$ is analytic for $\zeta\in\mathbb{C}\setminus(-\infty,b_G^2]$, admitting continuous boundary values on $(-\infty,b_G^2)$.
		\item[]\textbf{Jump conditions:} The boundary values $\check{\mathfrak{g}}_\pm(\zeta)=\lim_{\epsilon\to0^+}\check{\mathfrak{g}}(\zeta\pm\im\epsilon)$ are related via
		\begin{alignat*}{2}
			\check{\mathfrak{g}}_+(\zeta)+\check{\mathfrak{g}}_-(\zeta)&=2\left(\xi\zeta^{1/2}-\zeta^{3/2}\right),&&\quad \zeta\in\hat\Sigma_{j}(\alpha),\\
			\check{\mathfrak{g}}_+(\zeta)-\check{\mathfrak{g}}_-(\zeta)&=\im\Omega_k(\xi,\alpha),&&\quad \zeta\in\hat\Gamma_{j,k}(\alpha),\quad k=0,\ldots,G-j,\\
			\check{\mathfrak{g}}_+(\zeta)+\check{\mathfrak{g}}_-(\zeta)&=0,&&\quad \zeta\in(-\infty,0),
		\end{alignat*}
		where $\Omega_k(\xi,\alpha)$ are real-valued constants.
		\item[]\textbf{Asymptotic condition (infinity):}
		\begin{equation*}
			\check{\mathfrak{g}}(\zeta)=\OO(\zeta^{-1/2}),\quad \zeta\to\infty.
		\end{equation*}
		\item[]\textbf{Asymptotic condition (left endpoint):}    \begin{equation}\label{eq:left_endpoint}
			\check{\mathfrak{g}}(\zeta)-\left(\xi\zeta^{1/2}-\zeta^{3/2}\right)\mp\frac{\im\Omega_0(\xi,\alpha)}{2}=\OO\left(\left|\zeta-\alpha^2\right|^{3/2}\right),\quad \zeta\to\alpha^2,~\zeta\in\compl^\pm.
		\end{equation}
		\item[]\textbf{Asymptotic condition (zero):}
		\begin{equation*}
			\check{\mathfrak{g}}(\zeta)\mp\frac{\im\Omega_0(\xi,\alpha)}{2}=\OO\left(\zeta^{1/2}\right),\quad \zeta\to0,\zeta\in\compl^\pm.
		\end{equation*}   
        \item[]\textbf{Asymptotic condition (right endpoint):} \begin{equation*}
			\check{\mathfrak{g}}(\zeta)-\left(\xi\zeta^{1/2}-\zeta^{3/2}\right)=\OO\left(\left|\zeta-b_G^2\right|^{1/2}\right),\quad \zeta\to b_G^2.
		\end{equation*}
		\item[]\textbf{Asymptotic condition (other endpoints):}
		For each $k=1,\ldots,G-j$ and $c\in\left\{b_{j+k-1},a_{j+k}\right\}$,
		\begin{equation*}
			\check{\mathfrak{g}}(\zeta)-\left(\xi\zeta^{1/2}-\zeta^{3/2}\right)\mp\frac{\im\Omega_{k}(\xi,\alpha)}{2}=\OO\left(\left|\zeta-c^2\right|^{1/2}\right),\quad \zeta\to c^2,~\zeta\in\compl^\pm.
		\end{equation*}
		
	\end{itemize}
\end{rhp}
We construct $F_j$ so that its zeroes correspond to points where \rhref{rhp:gmod} is solvable. We do this by first constructing the derivative $\check{\mathfrak{g}}'$ of a candidate solution $\check{\mathfrak{g}}$, i.e., we solve the following RHP:
\begin{rhp}\label{rhp:gprime}
	Find a function $\check{\mathfrak{g}}'$ with the following properties:
	\begin{itemize}
		\item[]\textbf{Analyticity:} $\check{\mathfrak{g}}'(\zeta)$ is analytic for $\zeta\in\mathbb{C}\setminus\left((-\infty,0]\cup\mathrm{cl}\left(\hat\Sigma_{j}(\alpha)\right)\right)$, admitting continuous boundary values on $(-\infty,0)\cup\hat\Sigma_{j}(\alpha)$.
		\item[]\textbf{Jump conditions:} The boundary values $\check{\mathfrak{g}}'_\pm(\zeta)=\lim_{\epsilon\to0^+}\check{\mathfrak{g}}'(\zeta\pm\im\epsilon)$ are related via
		\begin{alignat*}{2}
			\check{\mathfrak{g}}'_+(\zeta)+\check{\mathfrak{g}}'_-(\zeta)&=\frac{\xi}{\sqrt{\zeta}}-3\sqrt{\zeta},&&\quad \zeta\in\hat\Sigma_{j}(\alpha),\\
			\check{\mathfrak{g}}'_+(\zeta)+\check{\mathfrak{g}}'_-(\zeta)&=0,&&\quad \zeta\in(-\infty,0).
		\end{alignat*}
		\item[]\textbf{Asymptotic condition (infinity):}
		\begin{equation*}
			\check{\mathfrak{g}}'(\zeta)=\OO(\zeta^{-3/2}),\quad \zeta\to\infty.
		\end{equation*}
		\item[]\textbf{Asymptotic condition (left endpoint):}
		\begin{equation*}
			\check{\mathfrak{g}}'(\zeta)-\left(\frac{\xi}{2\sqrt{\zeta}}-\frac{3}{2}\sqrt{\zeta}\right)=\OO\left(\left|\zeta-\alpha^2\right|^{1/2}\right),\quad \zeta\to\alpha^2.
		\end{equation*}
		\item[]\textbf{Asymptotic condition (zero):}
		\begin{equation*}
			\check{\mathfrak{g}}'(\zeta)=\OO\left(\zeta^{-1/2}\right),\quad \zeta\to0.
		\end{equation*}
		\item[]\textbf{Asymptotic condition (other endpoints):}
		For each fixed endpoint $c\in\left\{a_{j+1},\ldots,a_G,b_j,\ldots,b_G\right\}$,
		\begin{equation*}
			\check{\mathfrak{g}}'(\zeta)-\left(\frac{\xi}{2\sqrt{\zeta}}-\frac{3}{2}\sqrt{\zeta}\right)=\OO\left(\left|\zeta-c^2\right|^{-1/2}\right),\quad \zeta\to c^2.
		\end{equation*}
	\end{itemize}
\end{rhp}
Let $\Tilde R_j(\zeta;\alpha)=\Tilde R_j(\zeta)$ be the function satisfying
\begin{equation*}
	\Tilde R_j(\zeta)^2= \begin{cases}\frac{(\zeta-\alpha^2)\prod_{k=j+1}^G(\zeta-a_k^2)}{\zeta\prod_{k=j}^G(\zeta-b_k^2)},&j<G,\\
		\frac{\zeta-\alpha^2}{\zeta(\zeta-b_G^2)},&j=G,
	\end{cases}
\end{equation*}
along with the condition $\Tilde R_j(\zeta)=\zeta^{-1/2}+\OO\left(\zeta^{-3/2}\right)$ as $\zeta\to\infty$. Then, a solution to \rhref{rhp:gprime} is
\begin{equation}\label{eq:jgsol}
	\check{\mathfrak{g}}'(\zeta)=\frac{\Tilde R_j(\zeta)}{2\pi\im}\int_{\hat\Sigma_{j}(\alpha)}\frac{\frac{\xi}{\sqrt{s}}-3\sqrt{s}}{\Tilde R_j^+(s)}\frac{\df s}{s-\zeta}.
\end{equation}
\begin{lemma}
	If $j=G$, \eqref{eq:jgsol} is the unique solution of \rhref{rhp:gprime}.
\end{lemma}
\begin{proof}
	By construction, \eqref{eq:jgsol} is a solution to \rhref{rhp:gprime}. To show uniqueness, let $\check{\mathfrak{g}}'_1,\check{\mathfrak{g}}'_2$ each be solutions of \rhref{rhp:gprime} and define
	\begin{equation*}
		H(\zeta)=\frac{\check{\mathfrak{g}}'_1(\zeta)-\check{\mathfrak{g}}'_2(\zeta)}{\Tilde R_j(\zeta)}.
	\end{equation*}
	Then, $H$ is analytic and $H(\zeta)=\OO(\zeta^{-1})$ as $\zeta\to\infty$. Thus, $H$ is identically zero and $\check{\mathfrak{g}}'_1=\check{\mathfrak{g}}'_2$.
\end{proof}
If $j=G$, it follows from a residue calculation that
\begin{equation*}
	\check{\mathfrak{g}}'_+(\zeta)+\check{\mathfrak{g}}'_-(\zeta)-\left(\frac{\xi}{\sqrt{\zeta}}-3\sqrt{\zeta}\right)=-\Tilde R_j(\zeta)\left(\xi-3\zeta+\frac{3}{2}\left(b_G^2-\alpha^2\right)\right),\quad \zeta\in(0,\alpha^2).
\end{equation*}
Now, consider the function
\begin{equation}\label{eq:gcheck}
	\check{\mathfrak{g}}(\zeta)=\int_{-\infty}^\zeta \check{\mathfrak{g}}'(\zeta')\df\zeta',
\end{equation}
where, for $\zeta\in\compl^\pm$, the integration path is the horizontal ray from $-\infty + \mathrm{i}\imag(\zeta)$ to $\zeta$.
By construction, $\check{\mathfrak{g}}$ solves \rhref{rhp:gmod} if 
\begin{equation}\label{eq:gap_int}
	\int_0^{\alpha^2}\left(\check{\mathfrak{g}}'_+(\zeta)+\check{\mathfrak{g}}'_-(\zeta)-\left(\frac{\xi}{\sqrt{\zeta}}-3\sqrt{\zeta}\right)\right)\df\zeta=0.
\end{equation} 
Thus, we define
\begin{equation*}
	F_G(\xi,\alpha)=-\int_0^{\alpha^2}\Tilde R_G(\zeta)\left(\xi-3\zeta+\frac{3}{2}\left(b_G^2-\alpha^2\right)\right)\df\zeta.
\end{equation*}
If $j<G$, \rhref{rhp:gprime} no longer has a unique solution. To amend this, let $\check R_j(\zeta;\alpha)=\check R_j(\zeta)$ be the function satisfying
\begin{equation*}
	\check R_j(\zeta)^2= \frac{\zeta-\alpha^2}{\zeta(\zeta-b_j^2)\prod_{k=j+1}^G(\zeta-a_k^2)(\zeta-b_k^2)},
\end{equation*}
along with the condition $\check R_j(\zeta)=\zeta^{-1/2+j-G}+\OO\left(\zeta^{-3/2+j-G}\right)$ as $\zeta\to\infty$. 
\begin{lemma}
	If $j<G$, all solutions to \rhref{rhp:gprime} can be expressed in the form
	\begin{equation}\label{eq:jleqgsol}
		\check{\mathfrak{g}}'(\zeta)=\frac{\Tilde R_j(\zeta)}{2\pi\im}\int_{\hat\Sigma_{j}(\alpha)}\frac{\frac{\xi}{\sqrt{s}}-3\sqrt{s}}{\Tilde R_j^+(s)}\frac{\df s}{s-\zeta}+P_{G-j-1}(\zeta)\check R_j(\zeta),
	\end{equation}
	where $P_{G-j-1}$ is a polynomial of degree at most $G-j-1$. 
\end{lemma}
\begin{proof}
	By construction, 
	\begin{equation*}
		\check{\mathfrak{g}}_1'(\zeta)=\frac{\Tilde R_j(\zeta)}{2\pi\im}\int_{\hat\Sigma_{j}(\alpha)}\frac{\frac{\xi}{\sqrt{s}}-3\sqrt{s}}{\Tilde R_j^+(s)}\frac{\df s}{s-\zeta},
	\end{equation*}
	is a solution to \rhref{rhp:gprime}. Let $\check{\mathfrak{g}}'_2$ be another solution to \rhref{rhp:gprime} and define
	\begin{equation*}
		H(\zeta)=\frac{\check{\mathfrak{g}}'_1(\zeta)-\check{\mathfrak{g}}'_2(\zeta)}{\check R_j(\zeta)}.
	\end{equation*}
	Then, $H$ is analytic and $H(\zeta)=\OO(\zeta^{G-j-1})$ as $\zeta\to\infty$, so $H$ is a polynomial of degree at most $G-j-1$. Thus, any solution of \rhref{rhp:gprime} must be of the form~\eqref{eq:jleqgsol}.
\end{proof}
If $j<G$, a residue calculation yields
\begin{multline*}
	\check{\mathfrak{g}}'_+(\zeta)+\check{\mathfrak{g}}'_-(\zeta)-\left(\frac{\xi}{\sqrt{\zeta}}-3\sqrt{\zeta}\right)\\
	=-\Tilde R_j(\zeta)\left(\xi-3\zeta+\frac{3}{2}\left(b_j^2-\alpha^2\right)+\frac{3}{2}\sum_{m=j+1}^G\left(b_m^2-a_m^2\right)\right)+2P_{G-j-1}(\zeta)\check R_j(\zeta),\quad \zeta\in\bigcup_{k=0}^{G-j}\hat\Gamma_{j,k}(\alpha).
\end{multline*}
Defined as in~\eqref{eq:gcheck}, $\check{\mathfrak{g}}$ solves \rhref{rhp:gmod} if $\check{\mathfrak{g}}'$ satisfies~\eqref{eq:gap_int} and
\begin{equation}\label{eq:gap_ints}
	\int_{\hat\Gamma_{j,k}(\alpha)}\left(\check{\mathfrak{g}}'_+(\zeta)+\check{\mathfrak{g}}'_-(\zeta)-\left(\frac{\xi}{\sqrt{\zeta}}-3\sqrt{\zeta}\right)\right)\df\zeta=0,
\end{equation}
for $k=1,\ldots,G-j$. We determine $P_{G-j-1}(\zeta)$ by enforcing~\eqref{eq:gap_ints}. That is, the coefficients of $P_{G-j-1}(\zeta)=\gamma_1+\ldots+\gamma_{G-j}\zeta^{G-j-1}$ are determined by the linear system
\begin{equation*}
	\sum_{\ell=1}^{G-j}\gamma_\ell\int_{\hat\Gamma_{j,k}(\alpha)}2\zeta^{\ell-1}\check R_j(\zeta)\df\zeta=\int_{\hat\Gamma_{j,k}(\alpha)}\Tilde R_j(\zeta)\left(\xi-3\zeta+\frac{3}{2}\left(b_j^2-\alpha^2\right)+\frac{3}{2}\sum_{m=j+1}^G\left(b_m^2-a_m^2\right)\right)\df\zeta,
\end{equation*}
for $k=1,\ldots,G-j$.
\begin{lemma}
	The $(G-j)\times(G-j)$ matrix defined by
	\begin{equation*}
		\check\bG=\left(\int_{\hat\Gamma_{j,k}(\alpha)}2\zeta^{\ell-1}\check R_j(\zeta)\df\zeta\right)_{1\leq k,\ell\leq G-j}
	\end{equation*}
	is invertible.
\end{lemma}
\begin{proof}
	The result follows from the argument of Lemma~\ref{lem:invert} applied to $\frac{1}{2}\check\bG$.
\end{proof}
As before, this matrix becomes ill-conditioned when $G-j$ is large due to the presence of the monomial basis. We instead solve an equivalent linear system with basis polynomials, each chosen to vanish at the midpoints of all but one of the gaps. See Remark~\ref{rem:basis}. 

Once $P_{G-j-1}$ has been determined in this manner, $\check{\mathfrak{g}}$ solves \rhref{rhp:gmod} if
\begin{equation*}
	0=F_j(\xi,\alpha):=\int_0^{\alpha^2}\left(2P_{G-j-1}(\zeta)\check R_j(\zeta)-\Tilde R_j(\zeta)\left(\xi-3\zeta+\frac{3}{2}\left(b_j^2-\alpha^2\right)+\frac{3}{2}\sum_{k=j+1}^G\left(b_k^2-a_k^2\right)\right)\right)\df\zeta.
\end{equation*} 
\begin{remark}
	For any given $\xi\in\real$, $\alpha\in[a_j,b_j)$, $F_j(\xi,\alpha)$ can be computed via appropriate Gauss--Chebyshev quadrature rules. Furthermore, the limiting value
	\begin{equation*}
		F_j(\xi,b_j):=\lim_{\alpha\to b_j}F_j(\xi,\alpha),
	\end{equation*}
	evaluates to $2b_G^3-2\xi b_G$ if $j=G$ and can be computed via appropriate Gauss--Jacobi quadrature rules if $j<G$. 
\end{remark}
For any fixed $\alpha\in[a_j,b_j]$, $F_j(\xi,\alpha)$ depends affinely on $\xi$, so the boundaries of the modulated regions are determined by
\begin{equation*}
	F_j\left(\xi_{j,1},a_j\right)=0,\quad F_j\left(\xi_{j,2},b_j\right)=0,\quad j=1,\ldots,G,
\end{equation*}
where the roots $\xi_{j,1},\xi_{j,2}$ can be computed by the secant method in a single step. Given $\xi\in\left(\xi_{j,1},\xi_{j,2}\right)$ in the $j$th modulated region, $\alpha_j(\xi)$ can then be determined by applying a scalar root-finding algorithm to solve
\begin{equation*}
	F_j\left(\xi,\alpha_j\right)=0,\quad a_j<\alpha_j<b_j.
\end{equation*}
We do not prove here that $F_j(\xi,\diamond)$ has exactly one root in $(a_j,b_j)$ for each $\xi\in(\xi_{j,1},\xi_{j,2})$, or that this root depends smoothly on $\xi$, although we observe this numerically for all examples we consider. See Remark~\ref{rem:alpha-root}.

	\bibliographystyle{plain}
	\bibliography{refs}

@article{Bilman2022,
	archivePrefix = {arXiv},
	arxivId = {2205.00153},
	author = {Bilman, D. and Nabelek, P. and Trogdon, T.},
	doi = {10.1016/j.physd.2023.133715},
	eprint = {2205.00153},
	issn = {01672789},
	journal = {Physica D: Nonlinear Phenomena},
	pages = {133715},
	title = {{Computation of large-genus solutions of the Korteweg–de Vries equation}},
	url = {http://arxiv.org/abs/2205.00153 https://linkinghub.elsevier.com/retrieve/pii/S0167278923000696},
	volume = {449},
	year = {2023}
}

@article{EffSG, 
	title={{Efficient computation of soliton gas primitive potentials}}, 
	volume={1}, 
	DOI={10.1017/jnw.2025.10012}, 
	journal={Journal of Nonlinear Waves}, 
	author={Ballew, C. and Bilman, D. and Trogdon,  T.}, year={2025}, 
	pages={e12}
	}

@article{RHISM,
	author = {C. Ballew and T. Trogdon},
	title = {{A Riemann–Hilbert approach to computing the inverse spectral map for measures supported on disjoint intervals}},
	journal = {Studies in Applied Mathematics},
	volume = {152},
	number = {1},
	pages = {31-72},
	doi = {https://doi.org/10.1111/sapm.12630},
	url = {https://onlinelibrary.wiley.com/doi/abs/10.1111/sapm.12630},
	eprint = {https://onlinelibrary.wiley.com/doi/pdf/10.1111/sapm.12630},
	year = {2024}
}

@article{Girotti2021,
	title = {{Rigorous asymptotics of a KdV soliton gas}},
	volume = {384},
	ISSN = {1432-0916},
	url = {http://dx.doi.org/10.1007/s00220-021-03942-1},
	DOI = {10.1007/s00220-021-03942-1},
	number = {2},
	journal = {Communications in Mathematical Physics},
	publisher = {Springer Science and Business Media LLC},
	author = {Girotti,  M. and Grava,  T. and Jenkins,  R. and McLaughlin,  K. D. T.-R.},
	year = {2021},
	pages = {733–784}
}

@article{primitive-potentials,
	title = {{Primitive potentials and bounded solutions of the KdV equation}},
	journal = {Physica D: Nonlinear Phenomena},
	volume = {333},
	pages = {148-156},
	year = {2016},
	issn = {0167-2789},
	doi = {https://doi.org/10.1016/j.physd.2016.04.002},
	url = {https://www.sciencedirect.com/science/article/pii/S0167278916301518},
	author = {S. Dyachenko and D. Zakharov and V. Zakharov},
}

@article{Girotti2023,
	title = {{Soliton versus the gas: Fredholm determinants,  analysis,  and the rapid oscillations behind the kinetic equation}},
	volume = {76},
	ISSN = {1097-0312},
	url = {http://dx.doi.org/10.1002/cpa.22106},
	DOI = {10.1002/cpa.22106},
	number = {11},
	journal = {Communications on Pure and Applied Mathematics},
	publisher = {Wiley},
	author = {Girotti,  M. and Grava,  T. and Jenkins,  R. and McLaughlin,  K. T.‐R. and Minakov,  A.},
	year = {2023},
	pages = {3233–3299}
}

@article{ZakharovM85,
	author = {Zakharov, V. E. and Manakov, S. V.},
	title = {{Construction of higher-dimensional nonlinear integrable systems and of their solutions}},
	journal = {Functional Analysis and Its Applications},
	volume = {19},
	number = {2},
	pages = {89--101},
	year = {1985},
	doi = {10.1007/BF01078388},
	url = {https://doi.org/10.1007/BF01078388}
}

@article{Zak71,
	Author = {V. Zakharov},
	Journal = {Sov. Phys. JETP},
	Number = {3},
	Pages = {538--541},
	Title = {Kinetic Equation for Solitons},
	Volume = {33},
	Year = {1971}
}

@article{sol-gas-survey,
	title = {{Soliton gas: Theory, numerics, and experiments}},
	author = {Suret, P. and Randoux, S. and Gelash, A. and Agafontsev, D. and Doyon, B. and El, G.},
	journal = {Phys. Rev. E},
	volume = {109},
	issue = {6},
	pages = {061001},
	numpages = {35},
	year = {2024},
	publisher = {American Physical Society},
	doi = {10.1103/PhysRevE.109.061001},
	url = {https://link.aps.org/doi/10.1103/PhysRevE.109.061001}
}

@article{ElK05,
	title = {{Kinetic Equation for a Dense Soliton Gas}},
	author = {El, G. A. and Kamchatnov, A. M.},
	journal = {Phys. Rev. Lett.},
	volume = {95},
	issue = {20},
	pages = {204101},
	numpages = {4},
	year = {2005},
	publisher = {American Physical Society},
	doi = {10.1103/PhysRevLett.95.204101},
	url = {https://link.aps.org/doi/10.1103/PhysRevLett.95.204101}
}

@article{GelashA18,
	title = {{Strongly interacting soliton gas and formation of rogue waves}},
	author = {Gelash, A. A. and Agafontsev, D. S.},
	journal = {Phys. Rev. E},
	volume = {98},
	issue = {4},
	pages = {042210},
	numpages = {12},
	year = {2018},
	publisher = {American Physical Society},
	doi = {10.1103/PhysRevE.98.042210},
	url = {https://link.aps.org/doi/10.1103/PhysRevE.98.042210}
}

@book{trogsworldllc,
	author = {T. Trogdon and S. Olver},
	title = {{Riemann–Hilbert Problems, Their Numerical Solution, and the Computation of Nonlinear Special Functions}},
	publisher = {Society for Industrial and Applied Mathematics},
	year = {2015},
	doi = {10.1137/1.9781611974201},
	address = {Philadelphia, PA},
	edition   = {},
	URL = {https://epubs.siam.org/doi/abs/10.1137/1.9781611974201},
	eprint = {https://epubs.siam.org/doi/pdf/10.1137/1.9781611974201}
}

@article{Olver2012,
	doi = {10.1007/s00211-012-0459-7},
	url = {https://doi.org/10.1007/s00211-012-0459-7},
	year = {2012},
	publisher = {Springer Science and Business Media {LLC}},
	volume = {122},
	number = {2},
	pages = {305--340},
	author = {S. Olver},
	title = {{A general framework for solving Riemann{\textendash}Hilbert problems numerically}},
	journal = {Numerische Mathematik}
}

@misc{KdVSolitonGas.jl, howpublished={https://github.com/cade-b/KdVSolitonGas.jl}, author={Ballew, C. and Bilman, D. and Trogdon, T.}, year={2026}}

@article{TrogdonOD12,
	title = {{Numerical inverse scattering for the Korteweg–de Vries and modified Korteweg–de Vries equations}},
	journal = {Physica D: Nonlinear Phenomena},
	volume = {241},
	number = {11},
	pages = {1003-1025},
	year = {2012},
	issn = {0167-2789},
	doi = {https://doi.org/10.1016/j.physd.2012.02.016},
	url = {https://www.sciencedirect.com/science/article/pii/S016727891200053X},
	author = {T. Trogdon and S. Olver and B. Deconinck}
}

@article{BilmanT17,
	archivePrefix = {arXiv},
	arxivId = {1508.01788},
	author = {Bilman, D. and Trogdon, T.},
	doi = {10.1007/s00220-016-2819-0},
	eprint = {1508.01788},
	issn = {14320916},
	journal = {Communications in Mathematical Physics},
	number = {2},
	pages = {805--879},
	title = {{Numerical Inverse Scattering for the Toda Lattice}},
	volume = {352},
	year = {2017}
}

@article{DeiftZ93,
	author = {Deift, P. and Zhou, X.},
	journal = {Annals of Mathematics},
	number = {2},
	pages = {295--368},
	title = {{A steepest descent method for oscillatory Riemann--Hilbert problems. Asymptotics for the MKdV Equation}},
	url = {http://www.jstor.org/stable/10.2307/2946540},
	volume = {137},
	year = {1993}
}

@article{olver_slevinsky_townsend_2020, title={{Fast algorithms using orthogonal polynomials}}, volume={29}, DOI={10.1017/S0962492920000045}, journal={Acta Numerica}, publisher={Cambridge University Press}, author={S. Olver and R. M. Slevinsky and A. Townsend}, year={2020}, pages={573–699}}

@article{Frames1,
	author = {Adcock, B. and Huybrechs, D.},
	title = {{Frames and Numerical Approximation}},
	journal = {SIAM Review},
	volume = {61},
	number = {3},
	pages = {443-473},
	year = {2019},
	doi = {10.1137/17M1114697},
	
	URL = { 
	
	https://doi.org/10.1137/17M1114697
	
	
	
	},
	eprint = { 
	
	https://doi.org/10.1137/17M1114697
	}
}

@article{Frames2,
	author  = {Adcock, B. and Huybrechs, D.},
	title   = {{Frames and Numerical Approximation II: Generalized Sampling}},
	journal = {Journal of Fourier Analysis and Applications},
	year    = {2020},
	volume  = {26},
	number  = {6},
	pages   = {87},
	doi     = {10.1007/s00041-020-09796-w}
}

@article{ShenSW01,
	title     = {{The potential theory of several intervals and its applications}},
	author    = {Shen, J. and Strang, G. and Wathen, A. J.},
	journal   = {Applied Mathematics \& Optimization},
	volume    = {44},
	number    = {1},
	pages     = {67--85},
	year      = {2001},
	publisher = {Springer},
	doi       = {10.1007/s00245-001-0011-0},
	url       = {https://doi.org/10.1007/s00245-001-0011-0}
}

@misc{OperatorApprox, howpublished={https://github.com/tomtrogdon/OperatorApproximation.jl}, author={Trogdon, T. and Lilly, K. and Ballew, C. and Vaes, W.}, year={2026}, note={Version 0.1.8, doi:10.5281/zenodo.19473704}}

@ARTICLE{prod-recov,
	author = {I. Egorova and M. Piorkowski and G. Teschl},
	title = {{Asymptotics of KdV shock waves via the Riemann--Hilbert approach}},
	journal = "Indiana Univ. Math. J.",
	fjournal = "Indiana University Mathematics Journal",
	volume = 73,
	year = 2024,
	issue = 2,
	pages = "645--690",
	issn = "0022-2518",
	coden = "IUMJAB",
	mrclass = "37K40, 35Q53 (37K45, 35Q15)",
}

@article{trefethenweideman2014,
	author = {Trefethen, L. N. and Weideman, J. A. C.},
	title = {{The Exponentially Convergent Trapezoidal Rule}},
	journal = {SIAM Review},
	volume = {56},
	number = {3},
	pages = {385--458},
	year = {2014},
	doi = {10.1137/130932132},
	url = {https://doi.org/10.1137/130932132},
}

@book{gautschi2012,
	author = {W. Gautschi},
	title = {{Numerical Analysis}},
	edition = {Second},
	publisher = {Birkh\"auser},
	address = {Boston, MA},
	year = {2012},
	isbn = {9780817682583},
	doi = {10.1007/978-0-8176-8259-0},
	url = {https://doi.org/10.1007/978-0-8176-8259-0},
}
\end{document}